\pdfoutput=1
\documentclass[10pt,twocolumn,letterpaper]{article}
\usepackage[pagenumbers]{cvpr}
\usepackage[T1]{fontenc}
\usepackage{tgtermes}
\usepackage{tgheros}
\usepackage{colortbl}
\usepackage{array}
\usepackage{adjustbox}
\definecolor{rankfirst}{HTML}{F5B6BA}
\definecolor{ranksecond}{HTML}{F9D1A5}
\definecolor{rankthird}{HTML}{FFF0AA}
\newcommand{\best}[1]{\cellcolor{rankfirst}#1}
\newcommand{\second}[1]{\cellcolor{ranksecond}#1}
\newcommand{\third}[1]{\cellcolor{rankthird}#1}
\newcommand{\metric}[2]{\ensuremath{#1\,\mathord{\pm}\,#2}}
\makeatletter
\apptocmd{\@maketitle}{%
  \par\begingroup
  \captionsetup{hypcap=false}%
  \centering
\includegraphics[width=\linewidth]{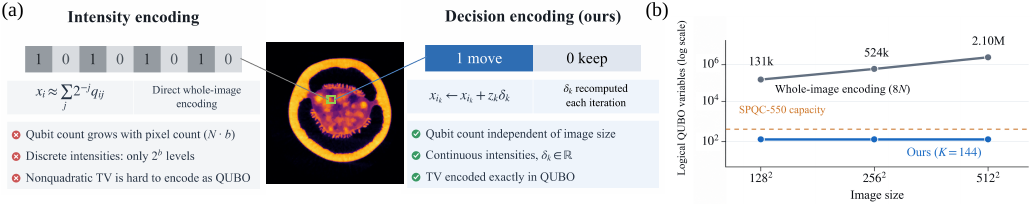}
\captionof{figure}{Intensity encoding versus decision encoding. (a) Left: existing methods encode the intensity of each pixel with $b$ qubits, so only $2^b$ intensity levels can be represented. Right: the proposed Decision-encoded Quantum Reconstruction (DeQuR) method assigns, at each iteration, one qubit to each of only $K$ pixels to decide whether the update of that pixel is applied; the updates are continuous. (b) Number of variables per call versus image size for the two encodings.}
\label{fig:1}
  \par\endgroup\vspace{12pt}%
}{}{\PackageError{dequr}{Unable to attach the first-page teaser}{}}
\makeatother

\patchcmd{\endabstract}{\vspace*{12pt}}{\par\vspace{0pt}}{}{%
  \PackageError{dequr}{Unable to compact the abstract ending}{}}

\patchcmd{\abstract}{\vspace*{12pt}}{\vspace*{6pt}}{}{%
  \PackageError{dequr}{Unable to compact the abstract heading}{}}

\AtBeginEnvironment{equation}{%
  \setlength{\abovedisplayskip}{6pt plus 2pt minus 4pt}%
  \setlength{\belowdisplayskip}{6pt plus 2pt minus 4pt}%
  \setlength{\belowdisplayshortskip}{4pt plus 3pt minus 3pt}%
}

\definecolor{cvprblue}{rgb}{0.21,0.49,0.74}
\usepackage[pagebackref,breaklinks,colorlinks,allcolors=cvprblue,unicode]{hyperref}
\hypersetup{pdftitle={High-Resolution and High-Precision CT Reconstruction Using Quantum Annealing under a Limited Qubit Budget}}
\def\confName{CVPR}
\def\confYear{2027}
\title{High-Resolution and High-Precision CT Reconstruction Using Quantum Annealing under a Limited Qubit Budget}
\author{Ao Wang$^{1}$ \quad Yikuang Yuluo$^{1}$ \quad Yujie Liu$^{1,2}$ \quad Shuangyang Zhong$^{1}$\\
Shaoyu Wang$^{3}$ \quad Haijun Yu$^{1}$ \quad Yixing Huang$^{1,*}$\\[0.6em]
{\normalsize $^{1}$Institute of Medical Technology, Peking University Health Science Center, Beijing, China}\\
{\normalsize $^{2}$College of Optoelectronic Engineering, Chongqing University, Chongqing, China}\\
{\normalsize $^{3}$School of Information Engineering, Nanchang University, Nanchang, China}\\[0.3em]
{\small $^{*}$Corresponding author: {\tt huangyx@pku.edu.cn}}}
\begin{document}
\maketitle
\begin{abstract}

The use of Ising hardware, such as quantum annealers and coherent Ising machines, represents an emerging paradigm for computed tomography (CT) reconstruction. However, these devices are currently limited to solving quadratic unconstrained binary optimization (QUBO) problems of restricted size. Existing methods encode the intensity of each pixel with multiple qubits, so the required number of qubits is the product of the number of pixels and the number of intensity bits, and a limited qubit budget makes it difficult to achieve both high image resolution and high intensity precision. We propose Decision-encoded Quantum Reconstruction (DeQuR), in which qubits represent update decisions instead of intensities: at each iteration, continuous pixel updates are generated on the classical side, and a QUBO of fixed size decides which of them are applied together. This decision encoding makes the size of each solve independent of the image size and keeps intensities continuous, thereby achieving both high resolution (up to $512\times512$ pixels in this work) and high precision under a limited qubit budget. Moreover, because each qubit decides only whether one pixel is updated, pairwise regularizers such as anisotropic total variation (TV) can be written into the QUBO exactly, without approximation or auxiliary variables. Systematic experiments on simulated and measured CT data, covering reconstruction quality, the effects of the solver and the initialization, and scaling with image size, show that DeQuR reliably achieves high-resolution, high-precision CT reconstruction and that the resulting QUBOs can be solved in closed loop on a coherent Ising machine.

\end{abstract}

\section{Introduction}\label{sec:1}

Devices such as quantum annealers~\cite{Johnson2011} and coherent Ising machines~\cite{McMahon2016,Inagaki2016} search for low-energy states of an Ising model through the evolution of a physical system. The Ising model is equivalent to the quadratic unconstrained binary optimization (QUBO) problem~\cite{Lucas2014}, and current devices accommodate hundreds to thousands of variables per call~\cite{Inagaki2016,McGeoch2020,QBosonKaiwu}. In computer vision, these devices have been applied to combinatorial problems such as permutation synchronization and shape matching~\cite{Birdal2021,Seelbach2021}. When the objective is nonquadratic or exceeds the capacity of a single call, a common practice is to approximate the nonquadratic composite objective by a quadratic one or to solve a sequence of local QUBOs iteratively, as in QuCOOP~\cite{Meli2025} and Q-Match~\cite{Seelbach2021}. In these works, the variables are themselves binary or permutations.

In contrast, inverse imaging problems such as computed tomography (CT) reconstruction present a fundamentally different challenge: the unknowns are continuous image intensities, and higher spatial resolution demands a substantially larger number of variables. Existing QUBO-based CT reconstruction (QUBO-CT) methods~\cite{Jun2023,Nau2023,Haga2024,Dremel2025,Lee2026a} encode the intensity of each pixel with $b$ qubits, so an image with $N$ pixels requires $N\cdot b$ qubits, and a limited qubit budget makes it difficult to achieve both high resolution and high intensity precision: whole-image encoding has been limited to images of at most $100\times100$ pixels, mostly with binary intensities or a few discrete levels~\cite{Jun2023,Nau2023,Nau2024,Haga2024,Dremel2025,Jun2025,Lee2025}. Recent studies alleviate this conflict from two directions. Region-wise refinement~\cite{Lee2026a,Lee2026b,Lee2026c} enlarges the image, but intensities are still limited to a few discrete levels (e.g., the four levels 0--3); variational approximation and dynamic interval encoding~\cite{Haga2024,Wang2026} improve intensity precision, but qubits remain tied to pixels, and images are only a few tens of pixels on a side. Moreover, regularizers such as total variation (TV) are commonly applied when reconstructing images from insufficient projection data. Due to the quadratic form of QUBO models, existing methods mainly rely on quadratic priors, such as squared differences between adjacent pixels~\cite{Ryou2026,Zhang2026,Wang2026,Lee2026c}, rather than standard TV regularization. Therefore, how to obtain both high resolution and high precision with a limited number of qubits, and how to write nonquadratic pairwise regularizers such as anisotropic TV into a QUBO exactly, remain open problems.

To address these problems, we propose DeQuR (Decision-encoded Quantum Reconstruction), in which qubits represent decisions rather than intensities (Fig.~\ref{fig:1}). In an iterative reconstruction framework, each iteration computes on the classical side a continuous update for each of $K$ pixels from the gradient and curvature. The projections couple these updates: updates that are beneficial individually may cancel each other when applied together. A QUBO therefore decides which updates are applied together. Its number of variables $K$ is set by the device capacity and does not depend on the image size, so a larger image only increases the number of iterations. The updates are real-valued and recomputed at every iteration, so intensities are not restricted to discrete levels. These two properties meet the requirements of high resolution and high precision, respectively. Because each qubit decides only whether one pixel takes its candidate value, the regularization term of each pair of adjacent pixels depends on only two qubits; nonquadratic pairwise regularizers such as anisotropic TV can therefore all be written into the QUBO exactly, without approximation or auxiliary variables.

Our contributions are as follows:

\begin{enumerate}

\item We propose a decision-encoded QUBO reformulation, in which qubits indicate whether continuous pixel updates are applied, so that CT reconstruction achieves both high resolution and high precision under a fixed per-call qubit budget.

\item For nonquadratic regularizers such as anisotropic TV, which are difficult to write into a QUBO exactly, we give an exact reformulation under decision encoding: with any pairwise regularizer, the objective change within one iteration can be written exactly as a local QUBO, without approximation or auxiliary variables.

\item For our objective, we derive adaptive candidate updates and pixel-selection scores from a single-pixel quadratic upper bound, allocating the qubits of each iteration to the pixels with the largest bound-predicted decrease.

\end{enumerate}

\begin{figure*}[t]
\centering
\includegraphics[width=\linewidth]{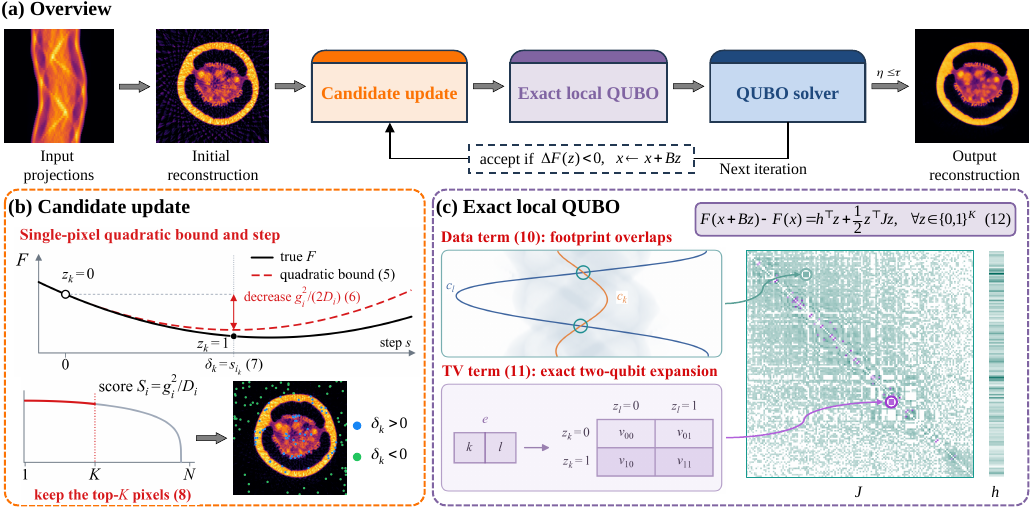}
\caption{Overview of DeQuR (example: a simulated pepper slice). (a) At each iteration, candidates are generated and a local QUBO is constructed on the classical side; a QUBO solver returns $z$, and the image is updated after $\Delta F$ is verified on the classical side. (b) Candidate updates: the update of each pixel is determined from a single-pixel quadratic upper bound, and the top $K$ pixels are selected by score. (c) Exact local QUBO: the data term comes from the overlaps between the projection footprints of the candidates, and the regularization term comes from a two-qubit expansion of each edge; together they determine the QUBO parameters $J$ (candidates ordered by pixel index) and $h$ of the local QUBO.}
\label{fig:2}
\end{figure*}

\section{Related Work}\label{sec:2}

\noindent\textbf{Quantum optimization in vision.}\quad Like Q-Match~\cite{Seelbach2021} and QuCOOP~\cite{Meli2025}, our method solves local QUBOs iteratively, but its variables are continuous intensities, binarity arises from update decisions, and the local QUBO exactly equals the change in the objective.

\noindent\textbf{CT reconstruction with QUBO.}\quad All existing methods encode pixel intensities with qubits. Whole-image encoding writes the entire image as a single QUBO. Most such reconstructions have at most $32\times32$ pixels~\cite{Jun2023,Nau2023,Haga2024,Dremel2025}; with predefined mass attenuation coefficients (MACs) as intensity levels, $100\times100$-pixel images with binary intensities or a few levels are reached~\cite{Jun2025,Lee2025}. Both the image size and the number of intensity bits are limited by the number of densely connected qubits~\cite{Nau2023,Dremel2025,Kourousias2026}.

For higher resolution, region-wise refinement~\cite{Lee2026a} first reconstructs a low-resolution image, then upsamples it level by level and writes only the subregions with large residuals as QUBOs; it reconstructs a $100\times100$-pixel phantom and a $60\times60$-pixel chest slice with intensities in $\lbrace 0,1,2,3\rbrace$. Its objective function lacks explicit regularization, relying instead on postprocessing such as interpolation and filtering for smoothing. Follow-up work restricts the solve to a $60\times60$-pixel region of interest in a $180\times180$-pixel image~\cite{Lee2026b} and solves its 10,800 variables with simulated annealing (SA) plus spin-error mitigation~\cite{Lee2026c}; intensities are still limited to a few discrete levels. For higher precision, Haga~\cite{Haga2024} uses 2 qubits per pixel and iteratively adjusts the real values that these qubits represent, and Wang et al.~\cite{Wang2026} maintain for each active pixel an intensity interval centered on the current estimate, shrink or expand it at each iteration, and refine it with 2 qubits. Both methods also iterate, but their qubits still encode pixel values: every pixel taking part in a solve occupies qubits, the size of a single QUBO grows with the number of pixels, and the images remain small. In DeQuR, a qubit indicates only whether a continuous update computed on the classical side is applied, and the number of variables $K$ per iteration does not depend on the image size.

For regularization, Nau et al.~\cite{Nau2024} add L2 and TV terms to $32\times32$-pixel reconstruction with 4 qubits per pixel, whereas other works mostly adopt quadratic priors such as squared differences between adjacent pixels or guided TV~\cite{Ryou2026,Zhang2026,Wang2026,Lee2026c}: under intensity encoding, a pair of adjacent pixels involves $2b$ qubits, expanding a nonquadratic potential produces terms of degree higher than two, and reducing the degree with auxiliary variables~\cite{Haga2024} further increases the number of qubits.

\noindent\textbf{Iterative CT reconstruction.}\quad DeQuR is itself an iterative reconstruction method, so we compare it with classical iterative reconstruction and recent sparse-view methods. Adaptive steepest descent--projection onto convex sets (ASD-POCS)~\cite{Sidky2008} is a representative method for sparse-view TV reconstruction, and implicit neural representations~\cite{Wu2023,Tian2025} and Gaussian representations~\cite{Zha2024,Wu2025} have recently been applied to sparse-view CT; we compare against representative methods from both families. Our candidate updates draw on the single-pixel idea of iterative coordinate descent (ICD)~\cite{Sauer1993,Thibault2007}, and selecting pixels by predicted decrease also appears in non-homogeneous ICD (NH-ICD)~\cite{Yu2011} and in the Gauss--Southwell--Lipschitz rule~\cite{Nutini2015}. Unlike these methods, which update one pixel at a time, we use a QUBO to decide jointly which of the $K$ updates are applied together.

\section{Preliminaries}\label{sec:3}

\noindent\textbf{QUBO and Ising devices.}\quad Ising devices search for low-energy states of $n$ spins $\sigma_k\in\lbrace -1,1\rbrace$, whose energy is determined by external fields acting on individual spins and pairwise couplings between spins~\cite{Lucas2014}. With $\sigma_k=2z_k-1$, the Ising energy can be written equivalently, up to a constant, as a quadratic function of binary variables $z_k\in\lbrace 0,1\rbrace$, which gives the QUBO problem

\begin{equation}
\min_{z\in\lbrace 0,1\rbrace^n}\ h^\top z+\tfrac12 z^\top Jz,
\label{eq:1}
\end{equation}

\noindent where $h\in\mathbb R^n$ contains the linear coefficients and $J\in\mathbb R^{n\times n}$ is a symmetric coupling matrix whose entry $J_{kl}$ corresponds to the coupling between spins $k$ and $l$. Since $z_k^2=z_k$, the diagonal of $J$ can be absorbed into $h$, so we assume $J_{kk}=0$ without loss of generality. We refer to Ising hardware, such as quantum annealers and coherent Ising machines, and to classical heuristic algorithms, such as SA~\cite{Kirkpatrick1983} and tabu search~\cite{Glover1989}, collectively as QUBO solvers.

\noindent\textbf{CT reconstruction.}\quad A CT image $x\in[0,1]^N$ has $N$ pixels, and the value of each pixel is a continuous attenuation coefficient normalized to $[0,1]$ rather than a binary value; $y\in\mathbb R^M$ denotes the log-transformed projections, and the $i$th column $a_i$ of the system matrix $A\in\mathbb R_{\ge0}^{M\times N}$ is the projection footprint of pixel $i$. The basic reconstruction model is

\begin{equation}
\min_{x\in[0,1]^N}\ \tfrac12\Vert Ax-y\Vert_2^2 .
\label{eq:2}
\end{equation}

\noindent When projection data are insufficient, Eq.~\eqref{eq:2} is underdetermined and sensitive to noise, and a regularization term $\lambda R(x)$ is added to improve reconstruction quality, most commonly TV~\cite{Rudin1992,Sidky2008}.

\section{Method}\label{sec:4}

Figure~\ref{fig:2} shows the overall pipeline of DeQuR. The input is the projection data $y$, from which DeQuR obtains an initial reconstruction and then iterates. Each iteration has three steps: the classical side generates continuous candidate updates for $K$ pixels from single-pixel quadratic upper bounds (Sec.~\ref{sec:4.2}, Fig.~\ref{fig:2}(b)); these candidates define a $K$-qubit local QUBO that exactly equals the change in the objective (Sec.~\ref{sec:4.3}, Fig.~\ref{fig:2}(c)); and a QUBO solver returns several states $z$, for each of which the classical side computes the true objective change $\Delta F$, takes the smallest one, and applies $x\leftarrow x+Bz$ only if $\Delta F<0$ (Fig.~\ref{fig:2}(a)). The iterations continue until the stopping rule is met (Sec.~\ref{sec:4.2}).

\subsection{Objective and framework}\label{sec:4.1}

Section~\ref{sec:4.3} shows that, under decision encoding, the per-iteration change of any pairwise regularizer can be written exactly as a QUBO, whether or not the potential is smooth or convex. This work uses anisotropic Charbonnier-TV, whose potential is smooth and strictly convex, as a representative example, from which the candidate updates and the stopping test are derived.

\noindent\textbf{Objective.}\quad With the aforementioned pairwise regularization, the model to be solved is

\begin{equation}
\begin{gathered}\min_{x\in[0,1]^N}F(x)=\tfrac12\Vert Ax-y\Vert_2^2+\lambda\sum_{e=(p,q)\in\mathcal N}\varphi(d_e),\\
\varphi_\varepsilon(d)=\sqrt{d^2+\varepsilon^2}-\varepsilon,\end{gathered}
\label{eq:3}
\end{equation}

\noindent where $\lambda>0$ is the regularization weight, $\mathcal N$ is the set of all horizontally and vertically adjacent pixel pairs (edges), $d_e=x_p-x_q$, and $\varphi$ is a potential function acting on the difference between adjacent pixels; regularizers of this kind are called pairwise. For example, $\varphi(d)=|d|$ is anisotropic TV, and the Charbonnier function $\varphi_\varepsilon$ is its smooth approximation, where $\varepsilon>0$ is a smoothing parameter and $\varphi_\varepsilon(d)\to|d|$ as $\varepsilon\to0$~\cite{Charbonnier1997}. We choose $\varphi=\varphi_\varepsilon$ because it is smooth and strictly convex. (i) Smoothness: $\varphi_\varepsilon$ is differentiable everywhere and has bounded curvature, so single-pixel candidates can be derived from quadratic upper bounds (Sec.~\ref{sec:4.2}), and the single-pixel updates of all pixels vanish exactly when the optimality conditions of problem~\eqref{eq:3} hold. (ii) Strict convexity: a strictly convex $\varphi_\varepsilon$ makes the overall objective strictly convex as well (the data term is strictly convex along the constant shift, since $A\mathbf 1\ne0$), so problem~\eqref{eq:3} still has a unique minimizer $x^\star$, even when $Ax=y$ has infinitely many solutions due to insufficient projection data. This minimizer can be computed independently by classical continuous optimizers and serves as a reference for testing whether the QUBO-based solution loses accuracy (Sec.~\ref{sec:5.3}).

\noindent\textbf{Decision representation.}\quad Let the number of variables per call be at most the qubit budget $K$. Starting from the current image $x$, each iteration selects $K$ distinct pixels $i_1,\dots,i_K$, gives each of them a real-valued update $\delta_k$ (chosen in Sec.~\ref{sec:4.2}, with $\delta_k=s_{i_k}$), and assigns a qubit $z_k$ to decide whether it is applied. The images reachable in one iteration are

\begin{equation}
x+Bz,\qquad z\in\lbrace 0,1\rbrace^K,
\label{eq:4}
\end{equation}

\noindent where $B=[\delta_1u_{i_1},\dots,\delta_Ku_{i_K}]\in\mathbb R^{N\times K}$ and $u_i$ is the unit vector of pixel $i$. The device receives only $K$ variables per iteration, independent of $N$, while $\delta_k$ is real-valued and recomputed at every iteration. Each qubit chooses between the current value and a proposed value, which has the same form as $\alpha$-expansion and fusion moves~\cite{Boykov2001,Lempitsky2010}; here, however, the subproblem is dense and generally nonsubmodular (Sec.~\ref{sec:4.3}), so it is passed to a general QUBO solver.

\subsection{Candidate updates}\label{sec:4.2}

Inspired by the single-pixel idea of ICD~\cite{Sauer1993,Thibault2007}, this section derives a quadratic upper bound of $F$ along a single-pixel direction, from which both the updates and the selection scores are obtained (Fig.~\ref{fig:2}(b)).

\noindent\textbf{Single-pixel upper bound.}\quad Let $g=\nabla F(x)$. When only pixel $i$ changes, by a step size $s$, the data term is a quadratic function of $s$ whose second derivative is $\Vert a_i\Vert_2^2$; each regularization term with pixel $i$ as an endpoint satisfies a half-quadratic upper bound with weight $w_e=1/\sqrt{d_e^2+\varepsilon^2}$~\cite{Geman1992,Hunter2004}. Combining the two gives

\begin{equation}
F(x+s u_i)\le F(x)+g_i s+\tfrac12 D_i s^2,
\label{eq:5}
\end{equation}

\noindent where $D_i=\Vert a_i\Vert_2^2+\lambda\sum_{e\ni i}w_e$, $e\ni i$ denotes the edges with pixel $i$ as an endpoint, and $D_i>0$ accounts for both the projection coverage and the regularization terms with adjacent pixels. The right-hand side of Eq.~\eqref{eq:5} is minimized at $s=-g_i/D_i$, which gives

\begin{equation}
F\Big(x-\frac{g_i}{D_i}u_i\Big)\le F(x)-\frac{g_i^2}{2D_i}.
\label{eq:6}
\end{equation}

\noindent\textbf{Update.}\quad The minimizer $-g_i/D_i$ of the upper bound is taken as the update of pixel $i$ and clipped to the feasible interval:

\begin{equation}
s_i=\Pi_{[0,1]}\big(x_i-g_i/D_i\big)-x_i ,
\label{eq:7}
\end{equation}

\noindent where $\Pi_{[0,1]}$ denotes clipping to $[0,1]$. Since $s_i$ minimizes the one-dimensional convex quadratic upper bound over the feasible interval, applying it alone necessarily decreases $F$. Its magnitude, at most $|g_i|/D_i$, is set by the gradient and the curvature: it is large far from the optimum and automatically tends to zero near it, so the updates can be refined continuously to arbitrary precision.

\noindent\textbf{Pixel selection.}\quad By Eq.~\eqref{eq:6}, $g_i^2/(2D_i)$ is the decrease guaranteed by the unclipped step of pixel $i$. With the score of the $i$th pixel defined as $S_i=g_i^2/D_i$, the $K$ qubits are allocated to the pixels with the largest $S_i$:

\begin{equation}
\lbrace i_1,\dots,i_K\rbrace=\underset{\mathcal S\subseteq\mathcal I,\ |\mathcal S|\le K}{\arg\max}\ \sum_{i\in\mathcal S}S_i,\;\mathcal I=\lbrace i:s_i\ne0\rbrace,
\label{eq:8}
\end{equation}

\noindent that is, the top $K$ movable pixels in descending order of $S_i$ are taken, or all of them if there are fewer than $K$. Dividing by $D_i$ accounts for curvature: a pixel with a large gradient but also a large curvature can take only a limited step. This score generalizes the Gauss--Southwell--Lipschitz rule~\cite{Nutini2015} to $K$ coordinates; random or residual-based selection spends qubits on pixels with little potential for decrease (Sec.~\ref{sec:5.4}). The update of candidate $k$ is denoted $\delta_k=s_{i_k}$.

\noindent\textbf{One qubit per pixel.}\quad Each candidate is given only one qubit: $z_k=1$ applies the update $\delta_k$, and $z_k=0$ keeps the current value. Since $F$ is convex, the single-pixel update in the opposite direction necessarily increases $F$, so no qubit is allocated to it, and the same qubit budget thus covers the largest number of pixels.

\noindent\textbf{Stopping rule.}\quad Let $\eta=\max_i|s_i|$ be the largest magnitude of the single-pixel updates (Eq.~\eqref{eq:7}) over all pixels. By (i) in Sec.~\ref{sec:4.1}, $\eta=0$ is exactly the first-order optimality (Karush--Kuhn--Tucker, KKT) condition of problem~\eqref{eq:3} on $[0,1]^N$; the iterations therefore stop when $\eta\le\tau$ and the relative change of the objective over the most recent window falls below a preset tolerance.

\subsection{Exact local QUBO}\label{sec:4.3}

Given the candidates, this section derives $h$ and $J$ such that $\Delta F(z)=F(x+Bz)-F(x)$ equals $h^\top z+\tfrac12 z^\top Jz$ for all $z\in\lbrace 0,1\rbrace^K$ (Fig.~\ref{fig:2}(c)). The derivation uses only the binary property $z_k^2=z_k$.

\noindent\textbf{Data term.}\quad Let $C=AB$, whose $k$th column $c_k=\delta_k a_{i_k}$ is the change in the projections caused by candidate $k$, and let $r=Ax-y$ be the current residual. The change in the data term is

\begin{equation}
\tfrac12\Vert r+Cz\Vert_2^2-\tfrac12\Vert r\Vert_2^2=r^\top Cz+\tfrac12 z^\top C^\top Cz .
\label{eq:9}
\end{equation}

\noindent Absorbing the diagonal of $C^\top C$ into the linear term gives

\begin{equation}
\begin{aligned}h^{\mathrm{data}}&=C^\top r+\tfrac12\mathrm{diag}(C^\top C),\\
J^{\mathrm{data}}_{kl}&=c_k^\top c_l=\delta_k\delta_l\,a_{i_k}^\top a_{i_l}\quad(k\ne l).\end{aligned}
\label{eq:10}
\end{equation}

\noindent $J^{\mathrm{data}}_{kl}$ is nonzero only when the projection footprints of the two candidates overlap. Since $A$ is nonnegative, two candidates that move in the same direction and have overlapping footprints have $J^{\mathrm{data}}_{kl}>0$ and partly cancel each other when applied together; such positive couplings make the subproblem generally nonsubmodular, so it cannot be solved exactly by graph cuts.

\noindent\textbf{Regularization term.}\quad The regularization term is not quadratic, but with one qubit per pixel, each edge $e=(p,q)$ involves at most two qubits. Let $p$ and $q$ be candidates $k$ and $l$, respectively; after the updates, the edge difference becomes $d_e+\Delta_kz_k+\Delta_lz_l$, where $\Delta_k=\delta_k$ and $\Delta_l=-\delta_l$, and the corresponding $\Delta$ is set to zero when an endpoint is not a candidate. This term is a function of two qubits, $\psi_e(z_k,z_l)=\lambda\varphi(d_e+\Delta_kz_k+\Delta_lz_l)$, whose four values we denote by $v_{ab}=\psi_e(a,b)$. Any function of two binary variables can be expanded exactly as

\begin{equation}
\begin{aligned}\psi_e(z_k,z_l)={}&v_{00}+(v_{10}-v_{00})z_k+(v_{01}-v_{00})z_l\\
&+(v_{11}-v_{10}-v_{01}+v_{00})z_kz_l,\end{aligned}
\label{eq:11}
\end{equation}

\noindent which can be verified by substituting the four assignments one by one. Each edge thus contributes $v_{10}-v_{00}$ to $h_k$, $v_{01}-v_{00}$ to $h_l$, and $v_{11}-v_{10}-v_{01}+v_{00}$ to $J_{kl}$; summing over all edges gives $h^{\mathrm{TV}}$ and $J^{\mathrm{TV}}$.

\noindent\textbf{Local QUBO.}\quad Let $h=h^{\mathrm{data}}+h^{\mathrm{TV}}$ and $J=J^{\mathrm{data}}+J^{\mathrm{TV}}$. Then

\begin{equation}
F(x+Bz)-F(x)=h^\top z+\tfrac12 z^\top Jz,\;\forall z\in\lbrace 0,1\rbrace^K.
\label{eq:12}
\end{equation}

\noindent Equations~\eqref{eq:9}--\eqref{eq:11} are identities, so Eq.~\eqref{eq:12} holds exactly; it is neither an approximation nor an upper bound. A term of isotropic TV involves three pixels and yields cubic terms when expanded, so it cannot be written directly as a QUBO. Substituting $z_k=(1+\sigma_k)/2$ gives an Ising model on $K$ spins, which can be submitted directly to a quantum annealer or a coherent Ising machine.

\begin{table*}[t]
\centering
\caption{Sparse-view (50-view) reconstruction quality. The simulated data have 15 slices per category, and the measured data have 3 datasets; we report mean \ensuremath{\pm} standard deviation across slices (standard deviation across seeds for DeQuR \ensuremath{\le}0.002 dB). Red, orange, and yellow backgrounds mark the top three in each column.}
\label{tab:1}
\small
\setlength{\tabcolsep}{3pt}
\renewcommand{\arraystretch}{1.05}
\begin{adjustbox}{max width=\linewidth}
\begin{tabular}{@{}l*{8}{c}@{}}
\toprule
Method & \multicolumn{2}{c}{Medical} & \multicolumn{2}{c}{Biological} & \multicolumn{2}{c}{Industrial} & \multicolumn{2}{c}{Measured} \\
\cmidrule(lr){2-3}\cmidrule(lr){4-5}\cmidrule(lr){6-7}\cmidrule(lr){8-9}
 & PSNR$\uparrow$ & SSIM$\uparrow$ & PSNR$\uparrow$ & SSIM$\uparrow$ & PSNR$\uparrow$ & SSIM$\uparrow$ & PSNR$\uparrow$ & SSIM$\uparrow$ \\
\midrule
FBP & \metric{27.59}{2.67} & \metric{0.520}{0.076} & \metric{26.39}{4.23} & \metric{0.394}{0.113} & \metric{26.55}{1.79} & \metric{0.456}{0.056} & \metric{27.45}{5.84} & \metric{0.416}{0.157} \\
SIRT~\cite{Gregor2008} & \metric{32.32}{2.50} & \metric{0.832}{0.044} & \metric{33.64}{2.50} & \metric{0.916}{0.042} & \metric{32.94}{2.12} & \metric{0.850}{0.047} & \metric{35.48}{6.08} & \metric{0.814}{0.137} \\
ASD-POCS~\cite{Sidky2008} & \third{\metric{35.05}{3.50}} & \second{\metric{0.905}{0.053}} & \metric{35.65}{2.70} & \metric{0.944}{0.033} & \metric{36.98}{3.46} & \third{\metric{0.942}{0.038}} & \second{\metric{36.51}{6.18}} & \second{\metric{0.860}{0.104}} \\
\midrule
SCOPE~\cite{Wu2023} & \metric{33.56}{2.75} & \metric{0.852}{0.064} & \metric{35.18}{2.25} & \metric{0.919}{0.026} & \metric{35.75}{1.96} & \metric{0.910}{0.022} & \metric{33.70}{6.04} & \metric{0.847}{0.109} \\
Spener~\cite{Tian2025} & \metric{34.54}{3.32} & \metric{0.896}{0.052} & \third{\metric{35.95}{2.01}} & \third{\metric{0.950}{0.034}} & \third{\metric{37.29}{2.43}} & \second{\metric{0.946}{0.020}} & \metric{34.97}{6.04} & \metric{0.832}{0.138} \\
DGR~\cite{Wu2025} & \second{\metric{35.71}{3.21}} & \third{\metric{0.900}{0.038}} & \second{\metric{37.50}{1.95}} & \second{\metric{0.951}{0.041}} & \best{\metric{39.17}{2.06}} & \metric{0.939}{0.022} & \third{\metric{35.66}{6.24}} & \third{\metric{0.857}{0.125}} \\
\midrule
Lee and Jun (SA)~\cite{Lee2026a} & \metric{28.11}{2.00} & \metric{0.695}{0.028} & \metric{29.54}{2.56} & \metric{0.849}{0.102} & \metric{30.43}{2.62} & \metric{0.788}{0.085} & \metric{31.48}{6.01} & \metric{0.740}{0.159} \\
DeQuR (this work) & \best{\metric{36.35}{2.96}} & \best{\metric{0.922}{0.032}} & \best{\metric{37.71}{2.16}} & \best{\metric{0.961}{0.029}} & \second{\metric{38.98}{1.94}} & \best{\metric{0.955}{0.017}} & \best{\metric{38.12}{6.36}} & \best{\metric{0.876}{0.115}} \\
\bottomrule
\end{tabular}
\end{adjustbox}
\end{table*}

\section{Experiments}\label{sec:5}

\begin{figure*}[t]
\centering
\includegraphics[width=\linewidth]{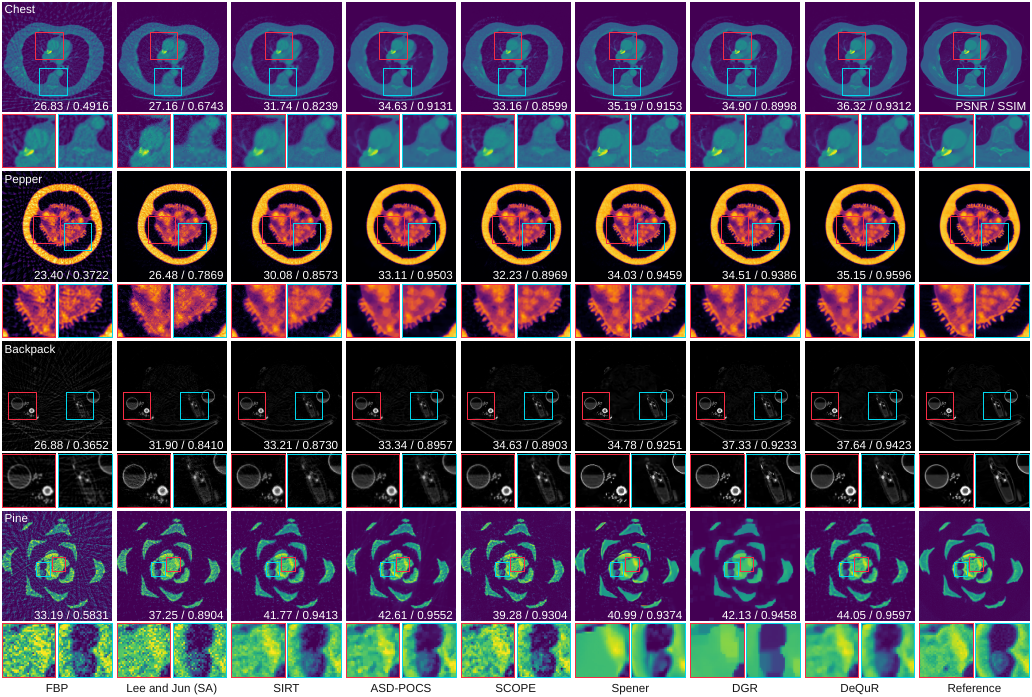}
\caption{Reconstructions of representative slices. The first three rows are simulated slices and the last row is the measured pine data; numbers give PSNR / SSIM, and magnifications of the boxed regions are shown below.}
\label{fig:3}
\end{figure*}

\subsection{Experimental setup}\label{sec:5.1}

\noindent\textbf{Data and geometry.}\quad The simulated data are 15 volumetric objects curated by R2-Gaussian~\cite{Zha2024}, originally from Open SciVis~\cite{Klacansky2017}, X-Plant~\cite{Verboven2022}, LIDC-IDRI~\cite{Armato2011,Clark2013}, and Pancreas-CT~\cite{Roth2016,Clark2013}; 3 slices are taken from each object, giving 45 images of $256\times256$ pixels, 15 in each of the medical, biological, and industrial categories. The measured data are the pine, seashell, and walnut projection datasets released by the Finnish Inverse Problems Society (FIPS)~\cite{Meaney2022a,Kamutta2022,Meaney2022b}, with 721-view FDK reconstructions~\cite{Feldkamp1984} as reference images. The geometry is 2D fan beam with 50 uniformly spaced projection angles, and the detector has 576 and 560 elements for the simulated and measured data, respectively. For the simulated data, the source-to-rotation-center distance (SOD) and the source-to-detector distance (SDD) are 2.5 and 3.5 times the image side length, respectively; the measured data use the scan geometry of each dataset. Poisson noise with an incident photon count of $I_0=10^6$ is added to all simulated projections.

\noindent\textbf{Implementation of DeQuR.}\quad All 45 simulated slices use $\lambda=5.72\times10^{-5}$ and $\varepsilon=0.01$. The qubit budget is $K=144$, the QUBO solver is SA~\cite{Kirkpatrick1983} (2 reads $\times$ 80 sweeps), and the initial image is the result of 300 iterations of the simultaneous iterative reconstruction technique (SIRT)~\cite{Gregor2008}. The iterations stop when $\eta\le\tau=10^{-4}$ and the relative change of the objective over the most recent window is at most $10^{-5}$. On an Ising device, the linear terms of the QUBO are written as couplings to a reference spin, so $K=144$ corresponds to 145 spins.

\noindent\textbf{Compared methods.}\quad We compare with the analytical method filtered backprojection (FBP); the iterative methods SIRT~\cite{Gregor2008} and ASD-POCS~\cite{Sidky2008}; the implicit-neural-representation-based methods SCOPE~\cite{Wu2023} and Spener~\cite{Tian2025}; the discretized Gaussian representation (DGR)~\cite{Wu2025}; and the QUBO-CT method of Lee and Jun~\cite{Lee2026a}. The last is reproduced following the region-wise multiscale framework of the original paper, with its QUBO subproblems solved by SA instead of the D-Wave hybrid solver used there; it is denoted Lee and Jun (SA) in Tab.~\ref{tab:1} and Fig.~\ref{fig:3}. Unless otherwise stated, the compared methods use the default parameters of their original implementations.

\noindent\textbf{Metrics.}\quad Peak signal-to-noise ratio (PSNR) and structural similarity (SSIM) are computed on the full image (data range 1); for methods with randomness, we report the mean over 5 random seeds. All experiments are run on an NVIDIA L40 GPU. Code and parameters will be made public.

\subsection{Reconstruction quality}\label{sec:5.2}

Table~\ref{tab:1} shows that DeQuR attains the highest mean PSNR and SSIM among the compared methods on both simulated and measured data (37.68\,dB on average over the three simulated categories). Compared with the intensity-encoding method Lee and Jun (SA), DeQuR uses a smaller QUBO per call and achieves an 8.3\,dB higher mean PSNR on the simulated data. The magnified regions in Fig.~\ref{fig:3} show that DeQuR suppresses reconstruction artifacts while preserving edges and fine structures well.

\begin{figure}[tb]
\centering
\includegraphics[width=\linewidth,trim=0bp 11bp 0bp 0bp]{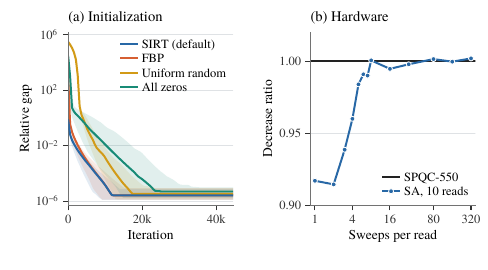}
\caption{(a) Relative gap between the objective and that of the L-BFGS-B solution versus the number of iterations for different initializations (median and interquartile range over 45 slices). (b) Closed loop on SPQC-550 ($K=288$, 10 iterations): ratio of the 10-iteration objective decrease of SA to that of the device for different numbers of sweeps.}
\label{fig:4}
\end{figure}

\subsection{Invariance of the final iterate}\label{sec:5.3}

\noindent\textbf{Changing the discrete solver.}\quad When SA is replaced by single-bit greedy search, two-bit greedy search, or tabu search (45 slices, 5 seeds each), all runs meet the stopping rule, and the mean PSNR and SSIM change by at most 0.005\,dB and $10^{-4}$, respectively (Tab.~\ref{tab:2}). The solver affects only the number of iterations; tabu search needs about 14\% more.

\begin{table}[tb]
\centering
\caption{Invariance of the final iterate (45 slices, 5 seeds per slice). \ensuremath{\Delta}PSNR (dB) and \ensuremath{\Delta}SSIM ($10^{-4}$) are relative to the default SA; iterations are the mean number of iterations per slice; the maximum gap is the largest relative gap between the objective at the final iterate and that of the L-BFGS-B solution.}
\label{tab:2}
\small
\setlength{\tabcolsep}{2.5pt}
\renewcommand{\arraystretch}{1.05}
\begin{tabular}{@{}
>{\raggedright\arraybackslash}p{\dimexpr.275\linewidth-2\tabcolsep\relax}
>{\centering\arraybackslash}p{\dimexpr.17\linewidth-2\tabcolsep\relax}
>{\centering\arraybackslash}p{\dimexpr.145\linewidth-2\tabcolsep\relax}
>{\centering\arraybackslash}p{\dimexpr.14\linewidth-2\tabcolsep\relax}
>{\centering\arraybackslash}p{.27\linewidth}@{}}
\toprule
Setting & $\Delta$PSNR & $\Delta$SSIM & Iters. & Max gap \\
\midrule
\multicolumn{5}{@{}l}{QUBO solver} \\
SA (default) & -- & -- & 12.3k & $2.2\times10^{-5}$ \\
Single-bit greedy & $-0.0001$ & $-0.01$ & 12.3k & $2.2\times10^{-5}$ \\
Two-bit greedy & $-0.0001$ & $-0.01$ & 12.3k & $2.2\times10^{-5}$ \\
Tabu search & $-0.0046$ & $-0.63$ & 14.1k & $2.9\times10^{-5}$ \\
\midrule
\multicolumn{5}{@{}l}{Continuous optimizers solving \eqref{eq:3} directly} \\
L-BFGS-B & $+0.0090$ & $+1.44$ & -- & Reference \\
APG & $+0.0090$ & $+1.44$ & -- & $1.0\times10^{-9}$ \\
MM-IRLS & $+0.0090$ & $+1.44$ & -- & $3.9\times10^{-10}$ \\
\bottomrule
\end{tabular}
\end{table}

\noindent\textbf{Comparison with the continuous reference solution.}\quad L-BFGS-B~\cite{Byrd1995}, accelerated projected gradient (APG)~\cite{Beck2009}, and majorization--minimization iteratively reweighted least squares (MM-IRLS)~\cite{Hunter2004} solve problem~\eqref{eq:3} directly until $\eta\le10^{-6}$, and all three give the same reference solution $x^\star$ (Tab.~\ref{tab:2}). The median relative objective gap between the final iterate of DeQuR and $x^\star$ is $2.6\times10^{-6}$, and the mean PSNR is 0.009\,dB lower; the gap comes from the looser stopping threshold $\tau=10^{-4}$. In every iteration, the relative error between the $\Delta F$ predicted by the local QUBO and the true change is at most $2.9\times10^{-16}$, confirming that the per-iteration reformulation itself is exact.

\noindent\textbf{Changing the initialization.}\quad When the SIRT initialization is replaced by FBP, all zeros, or uniform random values in $[0,1]$ (5 seeds each), all 45 slices meet the stopping rule, the mean PSNR of the final iterate changes by at most 0.014\,dB, and the relative objective gap to $x^\star$ is at most $2.8\times10^{-5}$. The initialization changes only the number of iterations needed to reach the final iterate (Fig.~\ref{fig:4}(a)).

\begin{table}[tb]
\centering
\caption{Replacing the candidate rules and removing joint QUBO selection (9 slices, $K=144$). The bold row is DeQuR; qubits are given as pixels per iteration \ensuremath{\times} qubits per pixel. The success criteria are given in Sec.~\ref{sec:5.4}; ``\textemdash'' denotes nonconvergence, and the $\alpha=1/4$ row averages only over the 5 successful slices; time is in minutes, and PSNR is the mean final value.}
\label{tab:3}
\fontsize{8}{9.4}\selectfont
\setlength{\tabcolsep}{2pt}
\renewcommand{\arraystretch}{1.05}
\begin{adjustbox}{max width=\linewidth}
\begin{tabular}{@{}lccccrr@{}}
\toprule
Selection & Magnitude & Qubits & Success & Iters. & Time & PSNR \\
\midrule
\multicolumn{7}{@{}l}{One rule replaced, QUBO kept} \\
\textbf{Score} & \textbf{Adaptive} & $144{\times}1$ & 9/9 & 10.7k & 9.5 & 37.81 \\
Random & Adaptive & $144{\times}1$ & 9/9 & 48.7k & 32.5 & 37.80 \\
Residual & Adaptive & $144{\times}1$ & 9/9 & 491.5k & 299 & 37.82 \\
Score & Preset & $72{\times}2$ & 9/9 & 31.9k & 23.9 & 37.79 \\
Random & Preset & $72{\times}2$ & 9/9 & 250.7k & 121 & 37.80 \\
Residual & Preset & $72{\times}2$ & 9/9 & 373.5k & 236 & 37.81 \\
\midrule
\multicolumn{7}{@{}l}{No joint QUBO selection: all 144 updates applied as $x_i+\alpha s_i$} \\
\multicolumn{3}{@{}l}{$\alpha=1$} & 0/9 & \textemdash & \textemdash & 32.91 \\
\multicolumn{3}{@{}l}{$\alpha=1/2$} & 0/9 & \textemdash & \textemdash & 32.93 \\
\multicolumn{3}{@{}l}{$\alpha=1/4$} & 5/9 & 36.8k & 14.1 & 37.21 \\
\multicolumn{3}{@{}l}{$\alpha=1/8$} & 9/9 & 59.1k & 21.5 & 37.76 \\
\bottomrule
\end{tabular}
\end{adjustbox}
\end{table}

\subsection{Roles of the framework components}\label{sec:5.4}

Table~\ref{tab:3} replaces the score and the magnitude derived from the single-pixel upper bound in Sec.~\ref{sec:4.2} with other rules, and tests applying all candidates without joint QUBO selection. The experiment uses 3 slices from the alphabetically first object of each of the medical, biological, and industrial categories (chest, beetle, and backpack), 9 slices in total, with the same parameters as the main experiment. A run is counted as successful when its relative objective gap to the continuous reference solution is at most $10^{-4}$ and the stopping rule of Sec.~\ref{sec:5.1} is met.

\noindent\textbf{Candidate rules.}\quad With random or residual-based selection, all 9 slices succeed and the final PSNR equals that of the reference solution (37.80--37.82\,dB), but the number of iterations is 4.6 and 46 times that of our method, respectively. A preset magnitude $\rho$ carries no direction, so each pixel must choose among the three updates $+\rho$, $-\rho$, and 0, which takes two qubits, and 144 qubits cover only 72 pixels per iteration; this replacement also succeeds on all slices, with 3.0--35 times as many iterations. The candidate rules can thus be replaced, and ours need the fewest iterations and the least time.

\noindent\textbf{Without joint QUBO selection.}\quad When all 144 candidates are applied as $x_i+\alpha s_i$, $\alpha=1$ and $1/2$ fall into a two-step oscillation on all 9 slices and fail to converge, and $\alpha=1/4$ succeeds on only 5/9. $\alpha=1/8$ succeeds on all slices, but needs 5.5 times as many iterations and 2.3 times as much time as our method (it also succeeds on all 45 slices, with 87.6k iterations on average). The admissible $\alpha$ depends on the slice and is unknown in advance, whereas joint QUBO selection needs no step size: it selects a mutually compatible subset in every iteration and reaches the same final iterate in fewer iterations and less time.

\begin{table}[tb]
\centering
\caption{Image size and qubit budget (3 seeds per cell). Each cell gives the mean number of iterations / runtime (minutes) when $\eta\le10^{-4}$ first holds; the maximum gap is the largest relative gap, within each row, between the objective at that point and that of the L-BFGS-B solution.}
\label{tab:4}
\fontsize{8}{9.4}\selectfont
\setlength{\tabcolsep}{2.3pt}
\renewcommand{\arraystretch}{1.05}
\begin{adjustbox}{max width=\linewidth}
\begin{tabular}{@{}lccccc@{}}
\toprule
$N$ & \multicolumn{4}{c}{Cost (iterations / min)} & Max gap \\
\cmidrule(lr){2-5}
 & $K=72$ & $K=144$ & $K=288$ & $K=576$ & \\
\midrule
$128^2$ & 1.9k / 0.6 & 1.5k / 0.7 & 1.2k / 0.8 & 1.0k / 2.2 & $4.8\times10^{-5}$ \\
$256^2$ & 16.9k / 12 & 8.7k / 7.2 & 6.5k / 6.0 & 6.5k / 14 & $3.6\times10^{-4}$ \\
$512^2$ & 188.9k / 407 & 94.2k / 225 & 48.1k / 111 & 24.1k / 88 & $1.9\times10^{-3}$ \\
\bottomrule
\end{tabular}
\end{adjustbox}
\end{table}

\subsection{Scalability with image size}\label{sec:5.5}

Scalability is tested on a high-resolution object from 2DeteCT~\cite{Kiss2023}, on a grid of three image sizes, $128\times128$, $256\times256$, and $512\times512$ pixels, and $K\in\lbrace 72,144,288,576\rbrace$, with $\lambda$ and $\varepsilon$ scaled with the pixel size and 3 seeds per cell; all 36 runs reach $\eta\le10^{-4}$ (Tab.~\ref{tab:4}). The number of variables per call is determined by $K$ alone: with $K=144$, all three image sizes use 144 variables, whereas whole-image encoding with 8 qubits per pixel would need about $2.1\times10^6$ qubits at $512\times512$ pixels (Fig.~\ref{fig:1}(b)). A larger image increases the number of iterations. Increasing $K$ reduces the number of iterations, which roughly halves with each doubling of $K$ at $512\times512$ pixels; but with $K=576$, each iteration solves a larger QUBO, and the total runtime is the highest at $128\times128$ and $256\times256$ pixels. Since $\eta$ is defined per pixel, more pixels leave a larger residual objective gap at the same $\eta$ (last column of Tab.~\ref{tab:4}); continuing until the stopping rule of Sec.~\ref{sec:5.1} is met reduces the maximum relative gap at $512\times512$ pixels to $6.2\times10^{-4}$.

\subsection{Executability on a physical device}\label{sec:5.6}

The executability of the reformulation is verified on the coherent Ising machine SPQC-550~\cite{QBosonKaiwu} with a head CT slice: the Ising coefficients are divided by their maximum absolute value and then quantized to 8-bit integers (int8), and each solve returns 10 states. Single-iteration tasks with $K=144$, 288, and 512 all run on the device, and the objective decrease reaches 99.97\%--99.98\% of that of floating-point SA. In 10 closed-loop iterations with $K=288$, the device reduces the objective from 0.6099 to 0.5055. Taking the 10-iteration decrease of the device as the baseline (Fig.~\ref{fig:4}(b)), the ratio for SA (10 reads per solve) is only 0.91--0.94 with 1--3 sweeps and lies between 0.995 and 1.002 from 8 sweeps on. The local QUBOs can therefore be solved directly on an existing coherent Ising machine and, together with the classical verification of $\Delta F$, complete closed-loop reconstruction.

\section{Discussion and limitations}\label{sec:6}

DeQuR does not depend on a particular QUBO solver: each local QUBO has the standard form accepted by quantum annealers and coherent Ising machines. We do not claim a quantum speedup; current Ising hardware remains limited in size and precision, and, as in QuCOOP~\cite{Meli2025}, our aim is a formulation that such hardware can execute today and that benefits directly as the hardware matures.

\noindent\textbf{Number of iterations.}\quad Because each solve contains a limited number of variables, larger images, and especially 3D volumes, need more iterations to converge. Candidates that update several pixels jointly may reduce the number of iterations.

\noindent\textbf{Other objectives.}\quad A term of isotropic TV involves three pixels and cannot be written exactly as a QUBO without auxiliary variables; encodings for such higher-order regularizers are left for future work. In addition, the candidates are derived from the single-pixel upper bound of the present objective; a unified rule that directly determines the candidate pixels and their magnitudes for general objectives is a direction for future research.

\section{Conclusion}\label{sec:7}

We presented DeQuR, in which qubits represent whether continuous pixel updates are applied rather than encoding pixel intensities. With this decision encoding, the number of variables per solve is set by the qubit budget instead of the image size, intensities remain continuous, and the per-iteration change of an objective with pairwise regularization is exactly a local QUBO. On simulated and measured sparse-view CT data, DeQuR achieved the highest mean PSNR and SSIM among the compared methods, agreed with the classical continuous reference solution, and scaled to $512\times512$ pixels with 144 variables per solve. The resulting local QUBOs were solved in closed loop on a coherent Ising machine. DeQuR thus brings high-resolution, high-precision CT reconstruction within reach of Ising hardware.

\par
{\small
\setlength{\bibsep}{0pt}
\renewcommand{\bibfont}{\small\setlength{\baselineskip}{10.5pt}}
\interlinepenalty=10000
\bibliographystyle{ieeenat_fullname}
\bibliography{references}
}

\clearpage
\appendix
\twocolumn[\centering\Large\textbf{Appendix}\vspace{1.0em}]
\noindent Appendices~\ref{sec:s1}--\ref{sec:s5} provide the complete derivations for Secs.~\ref{sec:3} and~\ref{sec:4} of the main paper, and Appendices~\ref{sec:s6} and~\ref{sec:s7} supplement the experiments of Sec.~\ref{sec:5}.

\section{Notation}\label{sec:s1}

Table~\ref{tab:symbols} summarizes the notation used in Secs.~\ref{sec:3} and~\ref{sec:4} of the main paper and in Secs.~\ref{sec:s2}--\ref{sec:s5}.

\begin{table*}[t]
\centering
\caption{Notation. The last column gives where each symbol is introduced in the main paper.}
\label{tab:symbols}
\small
\setlength{\tabcolsep}{4pt}
\renewcommand{\arraystretch}{1.1}
\begin{tabular}{@{}>{\raggedright\arraybackslash}p{0.14\linewidth}>{\raggedright\arraybackslash}p{0.17\linewidth}>{\raggedright\arraybackslash}p{0.53\linewidth}>{\raggedright\arraybackslash}p{0.11\linewidth}@{}}
\toprule
Symbol & Domain & Meaning & Main paper \\
\midrule
$x$, $N$ & $x\in[0,1]^N$ & Image to be reconstructed; number of pixels & Sec.~\ref{sec:3} \\
$y$, $M$ & $y\in\mathbb R^M$ & Log-transformed projections; number of rays & Sec.~\ref{sec:3} \\
$A$, $a_i$ & $A\in\mathbb R_{\ge0}^{M\times N}$ & System matrix; its $i$th column $a_i$ is the projection footprint of pixel $i$ & Sec.~\ref{sec:3} \\
$r$ & $r\in\mathbb R^M$ & Current residual, $r=Ax-y$ & Sec.~\ref{sec:4.3} \\
$\mathcal N$, $e=(p,q)$ & -- & Set of horizontally and vertically adjacent pixel pairs (edges); an edge & Sec.~\ref{sec:4.1} \\
$e\ni i$, $\mathcal N(i)$ & -- & Edges with pixel $i$ as an endpoint; 4-neighborhood of pixel $i$ & Sec.~\ref{sec:4.2} \\
$d_e$ & $d_e\in\mathbb R$ & Difference across edge $e$, $d_e=x_p-x_q$ & Sec.~\ref{sec:4.1} \\
$\varphi$, $\varphi_\varepsilon$, $\varepsilon$ & $\varepsilon>0$ & Pairwise potential; Charbonnier function $\varphi_\varepsilon(d)=\sqrt{d^2+\varepsilon^2}-\varepsilon$; smoothing parameter & Eq.~\eqref{eq:3} \\
$\lambda$ & $\lambda>0$ & Regularization weight & Eq.~\eqref{eq:3} \\
$F$, $x^\star$ & -- & Objective; unique minimizer of problem~\eqref{eq:3} & Sec.~\ref{sec:4.1} \\
$g$, $g_i$ & $g\in\mathbb R^N$ & Gradient $g=\nabla F(x)$; its $i$th entry & Sec.~\ref{sec:4.2} \\
$w_e$, $D_i$ & $w_e>0$, $D_i>0$ & Half-quadratic weight $w_e=1/\sqrt{d_e^2+\varepsilon^2}$; curvature of the single-pixel upper bound & Eq.~\eqref{eq:5} \\
$s_i$ & $s_i\in[-x_i,\,1-x_i]$ & Single-pixel update of pixel $i$ & Eq.~\eqref{eq:7} \\
$S_i$, $\mathcal I$ & $S_i\ge0$ & Score $S_i=g_i^2/D_i$; set of movable pixels $\mathcal I=\lbrace i:s_i\ne0\rbrace$ & Eq.~\eqref{eq:8} \\
$\eta$, $\tau$ & $\eta,\tau\ge0$ & Largest magnitude of the single-pixel updates, $\eta=\max_i\lvert s_i\rvert$; stopping threshold & Sec.~\ref{sec:4.2} \\
$K$ & Positive integer & Qubit budget, i.e., the maximum number of variables per call & Sec.~\ref{sec:4.1} \\
$i_k$, $\delta_k$ & -- & Pixel of candidate $k$; its update, $\delta_k=s_{i_k}$ & Secs.~\ref{sec:4.1}, \ref{sec:4.2} \\
$u_i$, $B$ & $B\in\mathbb R^{N\times K}$ & Unit vector of pixel $i$; $B=[\delta_1u_{i_1},\dots,\delta_Ku_{i_K}]$ & Eq.~\eqref{eq:4} \\
$z$ & $z\in\lbrace0,1\rbrace^K$ & Decision variables: $z_k=1$ applies candidate $k$, and $z_k=0$ keeps the current value & Eq.~\eqref{eq:4} \\
$C$, $c_k$ & $C\in\mathbb R^{M\times K}$ & $C=AB$; $c_k=\delta_ka_{i_k}$ is the change in the projections caused by candidate $k$ & Sec.~\ref{sec:4.3} \\
$\psi_e$, $v_{ab}$, $\Delta_k$ & -- & Regularization term of edge $e$ as a function of two qubits; its four values; contribution of candidate $k$ to the edge difference & Eq.~\eqref{eq:11} \\
$h$, $J$ & $h\in\mathbb R^K$, $J\in\mathbb R^{K\times K}$ & Linear coefficients and symmetric coupling matrix of the local QUBO ($J_{kk}=0$) & Eqs.~\eqref{eq:1}, \eqref{eq:12} \\
$\sigma$, $\tilde h$, $\tilde J$, $\sigma_0$ & $\sigma\in\lbrace-1,1\rbrace^K$ & Spins; Ising fields and couplings; reference spin & Sec.~\ref{sec:3}, Sec.~\ref{sec:s4.5} \\
\bottomrule
\end{tabular}
\end{table*}

\section{Objective and decision representation (Sec.~4.1)}\label{sec:s2}

\subsection{Derivatives of the potential and the gradient}\label{sec:s2.1}

The objective of Eq.~\eqref{eq:3} is
\[
\begin{aligned}
F(x)={}&\underbrace{\tfrac12\Vert Ax-y\Vert_2^2}_{F_{\mathrm{data}}(x)}\\
&+\underbrace{\lambda\sum_{e=(p,q)\in\mathcal N}\varphi_\varepsilon(x_p-x_q)}_{F_{\mathrm{TV}}(x)},\quad x\in[0,1]^N .
\end{aligned}
\]
The first and second derivatives of the Charbonnier function are
\[
\varphi_\varepsilon'(d)=\frac{d}{\sqrt{d^2+\varepsilon^2}},\qquad \varphi_\varepsilon''(d)=\frac{\varepsilon^2}{(d^2+\varepsilon^2)^{3/2}} .
\]
They give the two properties used in Sec.~\ref{sec:4.1} of the main paper:
\begin{itemize}
\item \textbf{Smoothness with bounded curvature}: $0<\varphi_\varepsilon''(d)\le 1/\varepsilon$. The function $\varphi_\varepsilon$ is differentiable everywhere, without the kink of $\lvert d\rvert$ at $d=0$, and its bounded second derivative is what the single-pixel quadratic upper bound below relies on.
\item \textbf{Strict convexity}: $\varphi_\varepsilon''(d)>0$ for all $d$.
\end{itemize}
In addition, $\varphi_\varepsilon$ is even, so $\varphi_\varepsilon'$ is odd.

\noindent\textbf{Gradient of the data term.}\quad With $r=Ax-y$, we have $\nabla F_{\mathrm{data}}(x)=A^\top r$, whose $i$th entry is $a_i^\top r$.

\noindent\textbf{Gradient of the regularization term.}\quad Only the edges with $i$ as an endpoint contain $x_i$. If $e=(i,q)$, the partial derivative of this edge with respect to $x_i$ is $\varphi_\varepsilon'(x_i-x_q)$; if $e=(p,i)$, it is $-\varphi_\varepsilon'(x_p-x_i)=\varphi_\varepsilon'(x_i-x_p)$, since $\varphi_\varepsilon'$ is odd. Hence, regardless of the order in which the endpoints are listed, the edge between pixel $i$ and its neighbor $j$ contributes $\varphi_\varepsilon'(x_i-x_j)$ to the partial derivative with respect to $x_i$.

Adding the two parts gives the gradient in explicit form:
\[
\begin{aligned}
g_i&=\frac{\partial F}{\partial x_i}\\
&=a_i^\top r+\lambda\sum_{j\in\mathcal N(i)}\frac{x_i-x_j}{\sqrt{(x_i-x_j)^2+\varepsilon^2}} .
\end{aligned}
\]
Computing $g$ requires one backprojection $A^\top r$ and differences with the four neighbors of each pixel, the same cost as one gradient-descent step.

\subsection{Strict convexity and the minimizer}\label{sec:s2.2}

Section~\ref{sec:4.1} of the main paper states that problem~\eqref{eq:3} has a unique minimizer $x^\star$ even when insufficient projection data leave $Ax=y$ with infinitely many solutions. This follows from the Hessian of $F$ being positive definite everywhere. For any $x$ and any direction $v\in\mathbb R^N$,
\[
\begin{aligned}
v^\top\nabla^2F(x)\,v={}&\Vert Av\Vert_2^2\\
&+\lambda\sum_{e=(p,q)\in\mathcal N}\varphi_\varepsilon''(x_p-x_q)\,(v_p-v_q)^2 .
\end{aligned}
\]
Both terms on the right-hand side are nonnegative, so the quadratic form vanishes only if both terms vanish:
\begin{enumerate}
\item The second term vanishes. Since $\lambda>0$ and $\varphi_\varepsilon''>0$, every pair of adjacent pixels satisfies $v_p=v_q$. The pixel grid is connected under 4-neighborhoods, so all entries of $v$ are equal, $v=c\mathbf 1$; this direction adds the same constant to all pixels.
\item The first term vanishes. Substituting $v=c\mathbf 1$ gives $c^2\Vert A\mathbf 1\Vert_2^2=0$. Since $A$ is nonnegative and at least one ray passes through the imaging region, $A\mathbf 1\ne0$, hence $c=0$.
\end{enumerate}
The quadratic form therefore vanishes only at $v=0$, and $F$ is strictly convex. On its own, the regularization term is flat along $v=c\mathbf 1$, and the data term is flat in the null space of $A$; the two flat sets intersect only at the zero vector, so their sum has no flat direction. Since $[0,1]^N$ is a nonempty compact convex set, the continuous strictly convex function $F$ has a unique minimizer $x^\star$ on it.

This property serves two purposes in the experiments. First, $x^\star$ can be computed independently by classical continuous optimizers such as L-BFGS-B, APG, and MM-IRLS, which yield the same solution and thus provide a reference for testing whether the QUBO-based solution loses accuracy (Sec.~\ref{sec:5.3} of the main paper). Second, the final iterate of DeQuR is determined by problem~\eqref{eq:3} alone and does not depend on the solver or the initialization (Sec.~\ref{sec:s5}).

\subsection{Meaning of the decision representation}\label{sec:s2.3}

Intensity encoding approximates the intensity of each pixel with $b$ qubits, so an image requires $Nb$ qubits: a higher resolution increases $N$, and a higher precision increases $b$. Both directly enlarge each solve.

DeQuR instead lets each qubit represent whether a continuous update is applied. In entrywise form, Eq.~\eqref{eq:4} reads
\[
x+Bz=x+\sum_{k=1}^K z_k\,\delta_k\,u_{i_k},\qquad z\in\lbrace0,1\rbrace^K .
\]
The $k$th column of $B$ is nonzero only at pixel $i_k$, where it takes the real value $\delta_k$. The $2^K$ images reachable in one iteration are the vertices of a box that has $x$ as one vertex and extends by $\delta_k$ along each of the $K$ coordinate directions. The qubit $z_k$ answers a single question: whether pixel $i_k$ keeps its current value or takes the value $x_{i_k}+\delta_k$ proposed by the classical side.

This separates two aspects:
\begin{itemize}
\item \textbf{Scale}: the number of variables per call is $K$, independent of $N$. A larger image requires more iterations, not more variables per solve.
\item \textbf{Precision}: $\delta_k$ is real-valued, is recomputed at every iteration from the current gradient and curvature (Sec.~\ref{sec:s3}), and shrinks as the iterations proceed, so the intensities can be refined to arbitrary precision rather than being restricted to fixed intensity levels.
\end{itemize}
Each qubit chooses between the current value and a proposed value, which has the same form as $\alpha$-expansion and fusion moves. The difference is that the binary subproblem here arises from CT projections and is dense and generally nonsubmodular (Sec.~\ref{sec:s4.1}), so it is passed to a general QUBO solver.

\section{Candidate updates and stopping test (Sec.~4.2)}\label{sec:s3}

Each iteration begins by answering two questions:
\begin{enumerate}
\item If a pixel moves alone, how far should it move? This gives the update $s_i$.
\item Among the $N$ pixels, which ones should receive the $K$ qubits? This gives the set of candidates.
\end{enumerate}
Both answers follow from the same single-pixel quadratic upper bound.

\subsection{Single-pixel quadratic upper bound (Eq.~(5))}\label{sec:s3.1}

Fix all other pixels and change only pixel $i$ by $s$, so that the image becomes $x+su_i$. We treat the two terms separately.

\noindent\textbf{The data term is exactly quadratic.}\quad Since $A(x+su_i)-y=r+s\,a_i$,
\[
\begin{aligned}
F_{\mathrm{data}}(x+su_i)&=\tfrac12\Vert r+s\,a_i\Vert_2^2\\
&=F_{\mathrm{data}}(x)+(a_i^\top r)\,s+\tfrac12\Vert a_i\Vert_2^2\,s^2 .
\end{aligned}
\]
This is an equality, and the second-order coefficient $\Vert a_i\Vert_2^2$ is the energy of the projection footprint of pixel $i$, which does not depend on $x$.

\noindent\textbf{The regularization term admits a half-quadratic upper bound.}\quad Only the edges $e\ni i$ change. Let $\beta_{e,i}=+1$ if $e=(i,q)$ and $\beta_{e,i}=-1$ if $e=(p,i)$; the new difference across the edge is then $d_e+\beta_{e,i}s$, with $\beta_{e,i}^2=1$.

Introduce the auxiliary function $\theta(t)=\sqrt{t+\varepsilon^2}-\varepsilon$ for $t\ge0$, so that $\varphi_\varepsilon(d)=\theta(d^2)$. Since
\[
\theta'(t)=\frac{1}{2\sqrt{t+\varepsilon^2}},\qquad \theta''(t)=-\frac{1}{4(t+\varepsilon^2)^{3/2}}<0,
\]
$\theta$ is concave and therefore lies below each of its tangent lines: $\theta(t)\le\theta(t_0)+\theta'(t_0)(t-t_0)$. Taking $t=(d_e+\beta_{e,i}s)^2$ and $t_0=d_e^2$, and noting that $2\theta'(d_e^2)=1/\sqrt{d_e^2+\varepsilon^2}=w_e$, we obtain
\[
\begin{aligned}
\varphi_\varepsilon(d_e+\beta_{e,i}s)
&\le\varphi_\varepsilon(d_e)+\tfrac{w_e}{2}\big[(d_e+\beta_{e,i}s)^2-d_e^2\big]\\
&=\varphi_\varepsilon(d_e)+\beta_{e,i}\,w_e d_e\,s+\tfrac12 w_e\,s^2 .
\end{aligned}
\]
The linear coefficient $\beta_{e,i}w_ed_e=\beta_{e,i}\varphi_\varepsilon'(d_e)$ is exactly the partial derivative of this edge term with respect to $x_i$, so the bound is tangent to the original function at $s=0$. The weight $w_e$ is large in flat regions where $\lvert d_e\rvert$ is small and small across edges, which is the reweighting of half-quadratic (majorization--minimization) methods.

\noindent\textbf{Combination.}\quad Summing over all $e\ni i$, multiplying by $\lambda$, and adding the data term,
\begin{itemize}
\item the constant terms sum to $F(x)$;
\item the linear terms sum to $a_i^\top r+\lambda\sum_{e\ni i}\beta_{e,i}\varphi_\varepsilon'(d_e)=g_i$;
\item the quadratic terms sum to $\tfrac12\big(\Vert a_i\Vert_2^2+\lambda\sum_{e\ni i}w_e\big)s^2=\tfrac12D_is^2$.
\end{itemize}
This gives Eq.~\eqref{eq:5} of the main paper:
\[
\begin{aligned}
F(x+su_i)\le Q_i(s)&:=F(x)+g_is+\tfrac12D_is^2,\\
D_i&=\Vert a_i\Vert_2^2+\lambda\sum_{e\ni i}w_e>0 .
\end{aligned}
\]
The bound $Q_i$ is no smaller than $F(x+su_i)$ for every $s$ and agrees with it in value and slope at $s=0$. In $D_i$, the term $\Vert a_i\Vert_2^2$ reflects the projection coverage, and $\lambda\sum_{e\ni i}w_e$ reflects the regularization terms with adjacent pixels.

\subsection{Update and single-pixel decrease (Eqs.~(6) and~(7))}\label{sec:s3.2}

$Q_i$ is an upward-opening parabola with its axis of symmetry at $s=-g_i/D_i$.

\noindent\textbf{Without constraints (Eq.~\eqref{eq:6}).}\quad Substituting $s=-g_i/D_i$ gives
\[
F\Big(x-\frac{g_i}{D_i}u_i\Big)\le Q_i\Big(-\frac{g_i}{D_i}\Big)=F(x)-\frac{g_i^2}{2D_i}.
\]

\noindent\textbf{Within the feasible interval (Eq.~\eqref{eq:7}).}\quad The updated value must satisfy $x_i+s\in[0,1]$, i.e., $s\in[-x_i,1-x_i]$. The minimizer of a one-dimensional parabola over an interval is the point of the interval closest to its axis of symmetry:
\[
s_i=\underset{s\in[-x_i,\,1-x_i]}{\arg\min}\ Q_i(s)=\Pi_{[0,1]}\Big(x_i-\frac{g_i}{D_i}\Big)-x_i .
\]

\noindent\textbf{Applying $s_i$ alone necessarily decreases $F$.}\quad Since $0$ lies in the feasible interval and $s_i$ minimizes the convex function $Q_i$ over it, the first-order optimality condition gives $Q_i'(s_i)\,(0-s_i)\ge0$, i.e., $-g_is_i\ge D_is_i^2$. Hence
\[
\begin{aligned}
F(x+s_iu_i)-F(x)&\le Q_i(s_i)-Q_i(0)\\
&=g_is_i+\tfrac12D_is_i^2\le-\tfrac12D_is_i^2 .
\end{aligned}
\]
Whenever $s_i\ne0$, applying it alone decreases $F$ by at least $\tfrac12D_is_i^2$.

\noindent\textbf{The updates become finer automatically.}\quad We have $\lvert s_i\rvert\le\lvert g_i\rvert/D_i$, and $s_i$ has the same sign as $-g_i$. Far from the optimum, the gradient and thus the update are large; near the optimum, the gradient tends to zero, and so does the update. The intensities therefore approach $x^\star$ continuously, without being restricted to fixed intensity levels.

\subsection{Selection score and one qubit per pixel (Eq.~(8))}\label{sec:s3.3}

\noindent\textbf{Why pixels are selected by $S_i=g_i^2/D_i$.}\quad By Eq.~\eqref{eq:6}, $g_i^2/(2D_i)$ is the decrease guaranteed by a single step of pixel $i$, and dropping the constant $1/2$ gives the score $S_i$. Since qubits are limited, they should be allocated to the pixels with the largest guaranteed decrease; the top $K$ movable pixels in $\mathcal I=\lbrace i:s_i\ne0\rbrace$ are therefore taken in descending order of $S_i$ (Eq.~\eqref{eq:8}), or all of them if there are fewer than $K$.

Compared with the gradient magnitude $\lvert g_i\rvert$ alone, $S_i$ divides by the curvature $D_i$. A pixel may have a large gradient, but if many rays pass through it or its differences with its neighbors are small (large $w_e$), $D_i$ is large, and the step it can take, $\lvert g_i\rvert/D_i$, is limited, as is the resulting decrease. $S_i$ accounts for this. In coordinate descent, selecting coordinates by $g_i^2/L_i$, where $L_i$ is the Lipschitz constant of coordinate $i$, is known as the Gauss--Southwell--Lipschitz rule; $S_i$ generalizes it to $K$ coordinates, with $D_i$ playing the role of $L_i$. Section~\ref{sec:5.4} of the main paper compares random and residual-based selection.

\noindent\textbf{Why one qubit per pixel suffices.}\quad Let $f_i(s)=F(x+su_i)$. Since $F$ is convex, $f_i$ is a one-dimensional convex function with $f_i'(0)=g_i$. When $s_i\ne0$, we have $g_i\ne0$, and $s_i$ has the same sign as $-g_i$. For any nonzero update $s'$ in the direction opposite to $s_i$ ($g_is'>0$), the convex function lies above its tangent line:
\[
f_i(s')\ge f_i(0)+f_i'(0)\,s'=F(x)+g_is'>F(x).
\]
That is, for a single pixel, moving in the opposite direction necessarily increases $F$, so no option needs to be reserved for it. Each candidate only chooses between ``no change'' and ``move by $s_i$'', and one qubit suffices.

If the update carried no direction, e.g., a preset magnitude $\rho$, each pixel would have to choose among $+\rho$, $-\rho$, and $0$, which takes two qubits, and the same budget would cover only half as many pixels (Tab.~\ref{tab:3} of the main paper).

\subsection{Stopping test and optimality conditions}\label{sec:s3.4}

Section~\ref{sec:4.2} of the main paper defines $\eta=\max_i\lvert s_i\rvert$ and uses it to detect the final iterate. We show that $\eta=0$ is exactly the KKT condition of problem~\eqref{eq:3}.

Problem~(3) minimizes a convex function over the box $[0,1]^N$, and its KKT conditions can be written pixel by pixel:
\[
\begin{cases}
g_i\ge0, & x_i=0,\\
g_i=0, & 0<x_i<1,\\
g_i\le0, & x_i=1.
\end{cases}
\]
Intuitively, at the lower bound the negative gradient can only point out of the feasible set (only a further decrease of $x_i$ could lower $F$, which is no longer possible); the upper bound is analogous; and in the interior, the gradient must vanish.

On the other hand, since $D_i>0$, the update $s_i=\Pi_{[0,1]}(x_i-g_i/D_i)-x_i$ vanishes in the following three cases:
\begin{itemize}
\item $x_i=0$: $\Pi_{[0,1]}(-g_i/D_i)=0\iff -g_i/D_i\le0\iff g_i\ge0$;
\item $0<x_i<1$: $\Pi_{[0,1]}(x_i-g_i/D_i)=x_i\iff g_i=0$;
\item $x_i=1$: $\Pi_{[0,1]}(1-g_i/D_i)=1\iff -g_i/D_i\ge0\iff g_i\le0$.
\end{itemize}
The three cases correspond one to one with the KKT conditions, so
\[
\begin{aligned}
\eta=0&\iff s_i=0\ \ (\forall i)\\
&\iff x\ \text{satisfies the KKT conditions of problem (3)}\\
&\iff x=x^\star .
\end{aligned}
\]
The last step uses Sec.~\ref{sec:s2.2}: since $F$ is strictly convex, $x^\star$ is the only point that satisfies the KKT conditions.

$\eta$ is the largest entry of the projected gradient scaled by the curvature $D_i$, and it has the same unit as the pixel intensities. A small $\eta$ means that, at the current image, no single pixel can move far on its own. Accordingly, the main paper stops when $\eta\le\tau$ and the relative change of the objective over a window falls below a preset tolerance.

\section{Exact local QUBO (Sec.~4.3)}\label{sec:s4}

Each candidate decreases $F$ when applied alone, but candidates applied together interact: when two pixels are crossed by the same rays, their corrections to the residual add up; when two adjacent pixels move simultaneously, the difference across their shared edge changes with both updates. When all candidates are applied together, these interactions can increase the objective instead of decreasing it. A mutually compatible subset must therefore be selected from the $2^K$ possible assignments.

This section shows that, under the decision representation $x+Bz$, the true change of the objective
\[
\Delta F(z)=F(x+Bz)-F(x)=\Delta F_{\mathrm{data}}(z)+\Delta F_{\mathrm{TV}}(z)
\]
equals a quadratic function $h^\top z+\tfrac12z^\top Jz$ for all $2^K$ assignments of $z$ (Eq.~\eqref{eq:12}). The derivation involves no approximation and no auxiliary variables; it uses only the binary property $z_k^2=z_k$.

\subsection{Data term (Eqs.~(9) and~(10))}\label{sec:s4.1}

Let $C=AB$. The $k$th column of $B$ is $\delta_ku_{i_k}$, so the $k$th column of $C$ is $c_k=\delta_ka_{i_k}$, the change in the projections when only candidate $k$ is applied. Since $A(x+Bz)-y=r+Cz$,
\[
\begin{aligned}
\Delta F_{\mathrm{data}}(z)
&=\tfrac12\Vert r+Cz\Vert_2^2-\tfrac12\Vert r\Vert_2^2\\
&=r^\top Cz+\tfrac12z^\top C^\top Cz ,
\end{aligned}
\]
which is Eq.~\eqref{eq:9}. Writing it out entrywise and splitting the quadratic part into the terms with $k=l$ and $k\ne l$,
\[
\begin{aligned}
\Delta F_{\mathrm{data}}(z)={}&\sum_k(c_k^\top r)\,z_k+\tfrac12\sum_k\Vert c_k\Vert_2^2\,z_k^2\\
&+\tfrac12\sum_k\sum_{l\ne k}(c_k^\top c_l)\,z_kz_l .
\end{aligned}
\]
Since $z_k^2=z_k$, the diagonal terms can be absorbed into the linear term, which gives Eq.~\eqref{eq:10}:
\[
\begin{aligned}
h_k^{\mathrm{data}}&=\delta_k\,a_{i_k}^\top r+\tfrac12\delta_k^2\Vert a_{i_k}\Vert_2^2,\\
J_{kl}^{\mathrm{data}}&=\delta_k\delta_l\,a_{i_k}^\top a_{i_l}\ \ (k\ne l),\qquad J_{kk}^{\mathrm{data}}=0 .
\end{aligned}
\]
$h_k^{\mathrm{data}}$ is exactly the change in the data term when only candidate $k$ is applied.

\noindent\textbf{Meaning of the couplings.}\quad $J_{kl}^{\mathrm{data}}$ is proportional to the inner product $a_{i_k}^\top a_{i_l}$ of the two projection footprints and is nonzero only when the two pixels are crossed by a common ray. Since a ray traverses the entire image, the couplings between candidates are typically dense and are not confined to adjacent pixels.

Since $A$ is nonnegative, $a_{i_k}^\top a_{i_l}\ge0$. When two candidates move in the same direction ($\delta_k\delta_l>0$) and their footprints overlap, $J_{kl}^{\mathrm{data}}>0$: both try to correct the residual on the same rays, applying them together overcorrects it, and $J_{kl}^{\mathrm{data}}$ is exactly this extra cost, so the joint decrease is smaller than the sum of the individual decreases.

\noindent\textbf{Nonsubmodularity.}\quad A binary quadratic function $\tfrac12z^\top Jz$ is submodular if and only if $J_{kl}\le0$ for all $k\ne l$, and submodular problems can be solved exactly by graph cuts. CT projections produce many positive couplings, so the local subproblem is generally both dense and nonsubmodular and is passed to a general QUBO solver.

\subsection{Pairwise regularization term (Eq.~(11))}\label{sec:s4.2}

The regularization term is not quadratic and cannot be expanded directly as the data term is. The key is that each pixel uses one qubit: an edge $e=(p,q)$ connects only two pixels and therefore involves at most two qubits. The derivation below places no requirement on the potential $\varphi$, which need be neither smooth nor convex; it applies to anisotropic TV $\lvert d\rvert$, the Charbonnier function, and nonconvex edge-preserving potentials alike.

Let $\mathcal C=\lbrace i_1,\dots,i_K\rbrace$ be the set of candidate pixels in the current iteration. We distinguish three cases according to whether the endpoints of an edge are candidates.

\noindent\textbf{Case 1: neither endpoint is a candidate.}\quad Neither pixel changes in this iteration, and the edge contributes nothing.

\noindent\textbf{Case 2: exactly one endpoint is a candidate.}\quad Let $p=i_k$ and $q\notin\mathcal C$. After the update, the edge difference is $d_e+\delta_kz_k$, and the regularization term of this edge depends only on $z_k$: $\psi_e(z_k)=\lambda\varphi(d_e+\delta_kz_k)$. With $v_{00}=\lambda\varphi(d_e)$ and $v_{10}=\lambda\varphi(d_e+\delta_k)$, for $z_k\in\lbrace0,1\rbrace$,
\[
\psi_e(z_k)-v_{00}=(v_{10}-v_{00})\,z_k .
\]
This edge only adds $v_{10}-v_{00}$ to $h_k$ and produces no coupling. If the candidate is the other endpoint ($q=i_l$, $p\notin\mathcal C$), the edge difference is $d_e-\delta_lz_l$; with $v_{01}=\lambda\varphi(d_e-\delta_l)$, the edge adds $v_{01}-v_{00}$ to $h_l$.

\noindent\textbf{Case 3: both endpoints are candidates.}\quad Let $p=i_k$ and $q=i_l$. After the update, the edge difference is
\[
\begin{gathered}
(x_p+\delta_kz_k)-(x_q+\delta_lz_l)=d_e+\Delta_kz_k+\Delta_lz_l,\\
\Delta_k=\delta_k,\qquad \Delta_l=-\delta_l .
\end{gathered}
\]
The regularization term of this edge, $\psi_e(z_k,z_l)=\lambda\varphi(d_e+\Delta_kz_k+\Delta_lz_l)$, is a function of two binary variables with only four values, denoted $v_{ab}=\psi_e(a,b)$ for $a,b\in\lbrace0,1\rbrace$. Writing it with four indicator functions and expanding gives
\[
\begin{aligned}
\psi_e(z_k,z_l)
={}&v_{00}(1-z_k)(1-z_l)+v_{10}\,z_k(1-z_l)\\
&+v_{01}(1-z_k)\,z_l+v_{11}\,z_kz_l\\
={}&v_{00}+(v_{10}-v_{00})\,z_k+(v_{01}-v_{00})\,z_l\\
&+(v_{11}-v_{10}-v_{01}+v_{00})\,z_kz_l ,
\end{aligned}
\]
which is Eq.~\eqref{eq:11}. It can be verified by substituting the four assignments: for $(z_k,z_l)=(0,0)$, the right-hand side reduces to $v_{00}$; for $(1,0)$ and $(0,1)$, it equals $v_{00}+(v_{10}-v_{00})=v_{10}$ and $v_{00}+(v_{01}-v_{00})=v_{01}$, respectively; and for $(1,1)$, all terms other than $v_{11}$ cancel, leaving $v_{11}$.

Subtracting the value $v_{00}$ before the update, this edge adds $v_{10}-v_{00}$ to $h_k$, $v_{01}-v_{00}$ to $h_l$, and $v_{11}-v_{10}-v_{01}+v_{00}$ to $J_{kl}$.

\noindent\textbf{The three cases are one formula.}\quad Cases~1 and~2 are special cases of Case~3 obtained by setting the corresponding $\Delta$ to zero for an endpoint that is not a candidate. For example, if $q\notin\mathcal C$, then $\Delta_l=0$, so $v_{01}=v_{00}$ and $v_{11}=v_{10}$, and the coefficients of $z_l$ and $z_kz_l$ vanish automatically. All edges can thus be handled by the same procedure.

\noindent\textbf{Meaning of the coupling and symmetric accumulation.}\quad The quantity $v_{11}-v_{10}-v_{01}+v_{00}$ measures the difference between applying two adjacent candidates together and applying them separately. For a convex potential, when the two move in the same direction, the edge difference is largely preserved, the joint change of the regularization term is no larger than the sum of the separate changes, and the coupling is nonpositive; when they move in opposite directions, the edge difference grows, and the coupling is nonnegative. This is the opposite of the data term: two candidates that move in the same direction partly cancel each other in the data term ($J^{\mathrm{data}}_{kl}>0$) but reinforce each other in the regularization term. The QUBO solver balances the two kinds of couplings. Since $J$ is symmetric with $J_{kk}=0$,
\[
\tfrac12z^\top Jz=\tfrac12\sum_{k\ne l}J_{kl}z_kz_l=\sum_{k<l}J_{kl}z_kz_l .
\]
Adding $v_{11}-v_{10}-v_{01}+v_{00}$ to both $J_{kl}$ and $J_{lk}$ therefore makes the coefficient of $z_kz_l$ in $\tfrac12z^\top Jz$ exactly this value. $J^{\mathrm{TV}}$ is nonzero only between adjacent candidates and is sparse; the dense part comes from $J^{\mathrm{data}}$.

\subsection{Assembling the local QUBO (Eq.~(12))}\label{sec:s4.3}

Summing over all edges gives $h^{\mathrm{TV}}$ and $J^{\mathrm{TV}}$. With $h=h^{\mathrm{data}}+h^{\mathrm{TV}}$ and $J=J^{\mathrm{data}}+J^{\mathrm{TV}}$, we obtain Eq.~\eqref{eq:12}:
\[
F(x+Bz)-F(x)=h^\top z+\tfrac12z^\top Jz,\qquad\forall z\in\lbrace0,1\rbrace^K .
\]
Every step in Eqs.~\eqref{eq:9}--\eqref{eq:11} is an identity, so Eq.~\eqref{eq:12} holds exactly for each of the $2^K$ assignments; it is neither a Taylor approximation nor an upper bound. The QUBO solver therefore minimizes the true change of the objective. Section~\ref{sec:5.3} of the main paper confirms this: the relative error between the $\Delta F$ predicted by the local QUBO and the true change is at most $2.9\times10^{-16}$, on the order of double-precision rounding.

Constructing $h$ and $J$ requires only the projection footprints of the $K$ candidates and their adjacent edges, not a quadratic expansion over the entire image.

\subsection{Comparison with intensity encoding and isotropic TV}\label{sec:s4.4}

The expansion above shows the condition under which Eq.~\eqref{eq:12} holds: each regularization term involves at most two qubits. This condition clarifies two other settings.

\noindent\textbf{Intensity encoding.}\quad When the intensity of each pixel is represented by $b$ qubits, an edge $e=(p,q)$ involves $2b$ binary variables. For a nonquadratic $\varphi$, the exact expansion of $\varphi(x_p-x_q)$ on $\lbrace0,1\rbrace^{2b}$ generally contains product terms of order up to $2b$ (order 16 for $b=8$), beyond the quadratic form of a QUBO; auxiliary variables must then be introduced to reduce the order, or the regularizer must be restricted to be quadratic. In DeQuR, each pixel occupies only one qubit per iteration, so the expansion of a pairwise regularizer is at most quadratic.

\noindent\textbf{Isotropic TV.}\quad The term of isotropic TV at pixel $p$ is $\sqrt{(x_p-x_{q_1})^2+(x_p-x_{q_2})^2+\varepsilon^2}$, where $q_1$ and $q_2$ are the right and lower neighbors of $p$, so a single term involves three pixels. When all three are candidates, this term is a function of three binary variables; expanding it with eight indicator functions as in Sec.~\ref{sec:s4.2} generally yields the cubic term $z_kz_lz_m$, which cannot be written as a QUBO without auxiliary variables. This is why the main paper uses pairwise regularization (Sec.~\ref{sec:6} of the main paper).

\subsection{From QUBO to Ising devices}\label{sec:s4.5}

Ising devices (quantum annealers and coherent Ising machines) search for low-energy states of spins $\sigma\in\lbrace-1,1\rbrace^K$. Substituting the correspondence $z=\tfrac12(\mathbf 1+\sigma)$ of Sec.~\ref{sec:3} into the local QUBO gives
\[
\begin{aligned}
&h^\top z+\tfrac12z^\top Jz\\
&=\tfrac12h^\top(\mathbf 1+\sigma)+\tfrac18(\mathbf 1+\sigma)^\top J(\mathbf 1+\sigma)\\
&=\underbrace{\tfrac12h^\top\mathbf 1+\tfrac18\mathbf 1^\top J\mathbf 1}_{\text{constant}}\\
&\quad+\Big(\tfrac12h+\tfrac14J\mathbf 1\Big)^{\!\top}\sigma+\tfrac12\sigma^\top\Big(\tfrac14J\Big)\sigma ,
\end{aligned}
\]
where the symmetry of $J$ gives $\mathbf 1^\top J\sigma=\sigma^\top J\mathbf 1$. Dropping the constant yields the Ising energy
\[
E(\sigma)=\tilde h^\top\sigma+\tfrac12\sigma^\top\tilde J\sigma,\qquad \tilde h=\tfrac12h+\tfrac14J\mathbf 1,\qquad \tilde J=\tfrac14J .
\]
The two differ only by a constant, so the ground state of $E$ corresponds to the minimum of $\Delta F$, and every state can be mapped back to an assignment by $z=\tfrac12(\mathbf 1+\sigma)$.

\noindent\textbf{Reference spin.}\quad Some devices accept only couplings between spins and no external fields $\tilde h$. In this case, a reference spin $\sigma_0$ is added, and the external fields are written as its couplings to the other spins:
\[
\tilde E(\sigma_0,\sigma)=\sigma_0\,\tilde h^\top\sigma+\tfrac12\sigma^\top\tilde J\sigma
=\tfrac12\begin{bmatrix}\sigma_0\\ \sigma\end{bmatrix}^{\!\top}
\begin{bmatrix}0&\tilde h^\top\\ \tilde h&\tilde J\end{bmatrix}
\begin{bmatrix}\sigma_0\\ \sigma\end{bmatrix}.
\]
$\tilde E$ is invariant under flipping all spins simultaneously: $\tilde E(-\sigma_0,-\sigma)=\tilde E(\sigma_0,\sigma)$. If the device returns a state with $\sigma_0=+1$, then $\tilde E(1,\sigma)=E(\sigma)$; if $\sigma_0=-1$, then $\tilde E(-1,\sigma)=-\tilde h^\top\sigma+\tfrac12\sigma^\top\tilde J\sigma=E(-\sigma)$. Both cases are handled by taking $\hat\sigma=\sigma_0\sigma$ and then $z=\tfrac12(\mathbf 1+\hat\sigma)$. Hence $K$ candidates correspond to $K+1$ spins on such devices: 145 spins for $K=144$ (Sec.~\ref{sec:5.1} of the main paper) and 289 spins for $K=288$ (Sec.~\ref{sec:5.6} of the main paper).

\section{How the three steps fit together}\label{sec:s5}

Sections~\ref{sec:s3} and~\ref{sec:s4} together explain why every iteration of DeQuR makes progress and why its final iterate is determined by problem~\eqref{eq:3} alone.

\noindent\textbf{A decreasing state exists in every iteration before $x^\star$ is reached.}\quad If the current image satisfies $x\ne x^\star$, then $\eta>0$ by Sec.~\ref{sec:s3.4}, so the set of movable pixels $\mathcal I$ is nonempty and there is at least one candidate. For any candidate $k$, the state that applies only this candidate is the unit vector $e_k$. By Eq.~\eqref{eq:12} and the single-pixel decrease of Sec.~\ref{sec:s3.2},
\[
\begin{aligned}
\min_{z\in\lbrace0,1\rbrace^K}\Delta F(z)&\le\Delta F(e_k)\\
&=F(x+\delta_ku_{i_k})-F(x)\\
&\le-\tfrac12D_{i_k}\delta_k^2<0 .
\end{aligned}
\]
The minimum of the local QUBO is strictly negative, so the iterations cannot stall at any point other than $x^\star$. Among the $2^K$ states, the QUBO solver searches for combinations that decrease $F$ more than any single candidate; Sec.~\ref{sec:5.4} of the main paper compares this with applying all candidates with a fixed step size.

\noindent\textbf{$F$ is nonincreasing.}\quad The classical side computes the true $\Delta F$ of every state returned by the solver, takes the smallest one, and applies it only if $\Delta F<0$. Hence $F(x^{(t)})$ is nonincreasing in $t$ and bounded below by $F(x^\star)$, so the sequence of objective values converges. This property does not depend on the quality of the solver: however poor the returned states are, $F$ never increases.

\noindent\textbf{The final iterate does not depend on the solver or the initialization.}\quad The solver and the initialization determine which candidates are selected in each iteration, the path taken, and the number of iterations. The stopping test $\eta$ depends only on the current image and problem~\eqref{eq:3}, and $x^\star$ is the only point with $\eta=0$ (Sec.~\ref{sec:s3.4}). Therefore, whether SA, greedy search, or tabu search is used, and whether the iterations start from SIRT, FBP, all zeros, or a random image, the final iterate that meets the stopping rule lies near $x^\star$. Table~\ref{tab:2} and Fig.~\ref{fig:4}(a) of the main paper confirm this experimentally: changing the solver changes the mean PSNR by at most 0.005\,dB, and changing the initialization changes it by at most 0.014\,dB.

\section{Additional results}\label{sec:s6}

\subsection{Convergence of the framework components (Sec.~5.4)}\label{sec:s6.1}

\begin{figure}[!htb]
\centering
\includegraphics[width=0.68\linewidth]{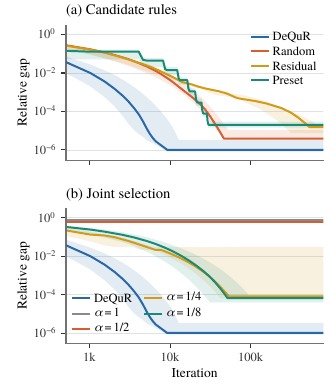}
\caption{Convergence of the settings in Tab.~\ref{tab:3} (3 slices each of chest, beetle, and backpack; $K=144$). Solid lines show the median over the 9 slices, and shaded bands the interquartile range. (a) Replacing the candidate rules while keeping the QUBO: Random and Residual denote random and residual-based selection, and Preset denotes a preset magnitude (two qubits per pixel). (b) Without joint QUBO selection: all 144 candidates are applied as $x_i+\alpha s_i$.}
\label{fig:s5}
\end{figure}

Figure~\ref{fig:s5} shows the convergence of each setting in Tab.~\ref{tab:3} of the main paper on the 9 slices. The vertical axis is the relative gap between the objective and that of the L-BFGS-B solution; each curve holds its final value after the run stops.

In (a), the replaced candidate rules still converge, but the objective decreases considerably more slowly; DeQuR reaches a relative gap on the order of $10^{-6}$ in about $10^4$ iterations. In (b), when joint QUBO selection is removed and all 144 candidates are applied as $x_i+\alpha s_i$, $\alpha=1$ and $1/2$ quickly fall into a two-step oscillation, with the relative gap stalling at about 0.8 and 0.6, respectively; $\alpha=1/4$ and $1/8$ continue to decrease but require several times as many iterations.

The two sets of results clarify the roles of the components. In (a), random selection, residual-based selection, and the preset magnitude all reach the same final iterate, showing that convergence does not depend on a particular candidate rule: since the classical side accepts only states that decrease the objective, the objective decreases monotonically however the candidates are generated (Sec.~\ref{sec:s5}). We adopt the rule of Eqs.~\eqref{eq:7} and~\eqref{eq:8} because the single-pixel upper bound provides the direction, the magnitude, and the guaranteed decrease at once, so that every qubit is allocated to a pixel with the largest current potential for decrease; this rule therefore needs the fewest iterations under the same budget. Panel (b) shows that joint selection cannot be replaced. The candidates are coupled through the projections and the regularizer, so applying them together makes them cancel each other or overshoot the minimizer. A fixed step size converges only if it is small enough, but the admissible $\alpha$ varies across slices and is unknown in advance, and a smaller step requires more iterations. Joint QUBO selection writes these couplings directly into $J$ and selects a mutually compatible subset among the $2^K$ assignments in every iteration, without tuning a step size and without sacrificing convergence speed.

\subsection{Image size and qubit budget (Sec.~5.5)}\label{sec:s6.2}

\begin{figure}[!htb]
\centering
\includegraphics[width=\linewidth]{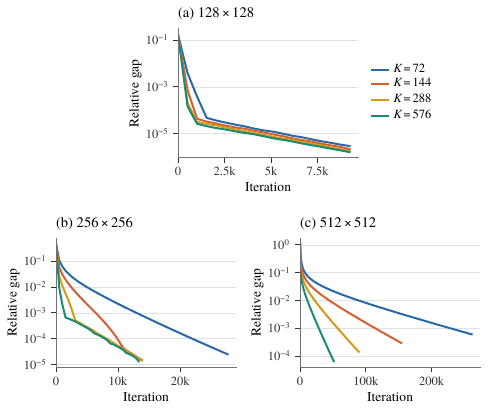}
\caption{Convergence curves for three image sizes and four qubit budgets. The vertical axis is the relative gap between the objective and that of the L-BFGS-B solution of the same size.}
\label{fig:s6}
\end{figure}

\begin{figure}[!htb]
\centering
\includegraphics[width=\linewidth]{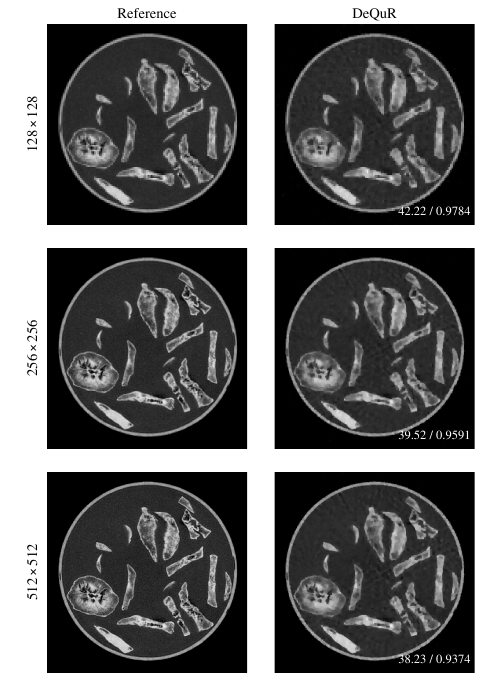}
\caption{Reconstructions of the three image sizes with $K=144$ (display window $[0,0.25]$). In each row, the left image is the reference and the right image is DeQuR; the numbers at the bottom right give PSNR / SSIM.}
\label{fig:s7}
\end{figure}

Figure~\ref{fig:s6} shows the convergence curves on the grid of Tab.~\ref{tab:4} of the main paper (one seed per cell; the curves of the three seeds nearly coincide). For all three image sizes, the number of variables per call is determined by $K$ alone. A larger image requires more iterations for the objective to decrease, whereas a larger $K$ reduces the number of iterations, which roughly halves with each doubling of $K$ at $512\times512$ pixels. Figure~\ref{fig:s7} shows the reconstructions of the three image sizes with $K=144$. The reference image, $\lambda$, and $\varepsilon$ differ between image sizes, so PSNR and SSIM are comparable only within the same size.

These results show that the qubit budget is a freely chosen quantity in DeQuR. The image size determines the number of iterations, and the budget determines how many pixels can be updated per iteration; neither constrains the other. With $K=72$, the $512\times512$ image also converges to the vicinity of the continuous optimum, and a larger budget reduces the number of iterations accordingly. In the current noisy intermediate-scale quantum (NISQ) era, hardware such as quantum annealers and coherent Ising machines offers a limited number of qubits; DeQuR can keep the size of each call within what the device can accommodate, regardless of the image size. As the number of available qubits grows, increasing $K$ alone reduces the number of iterations, with no change to the framework.

\subsection{Closed-loop reconstruction on a coherent Ising machine (Sec.~5.6)}\label{sec:s6.3}

\begin{figure}[!htb]
\centering
\includegraphics[width=\linewidth]{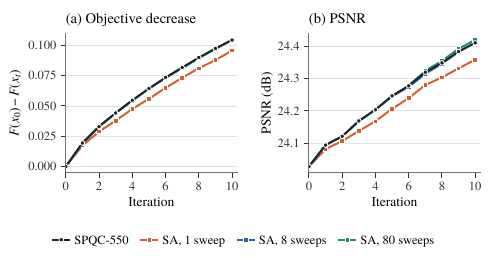}
\caption{Ten closed-loop iterations on SPQC-550 ($K=288$). (a) Cumulative objective decrease; (b) PSNR. SA uses 10 reads per solve, with the numbers of sweeps given in the legend.}
\label{fig:s8}
\end{figure}

Figure~\ref{fig:s8} shows the per-iteration results of the closed-loop experiment of Sec.~\ref{sec:5.6} of the main paper (head CT slice, $K=288$, 289 spins, 10 iterations). All runs start from the same initial image, and each run constructs its local QUBO in every iteration from its own accepted image. SPQC-550 returns an objective-decreasing state in every iteration; after 10 iterations, the objective decreases from 0.6099 to 0.5055, and the PSNR increases from 24.03\,dB to 24.41\,dB.

This experiment runs the complete DeQuR pipeline on a physical Ising device: the classical side constructs the local QUBO and verifies the change in the objective, the Ising machine solves only binary subproblems of fixed size, and alternating between the two completes the reconstruction. High-resolution, high-precision CT reconstruction is thus converted into a sequence of Ising problems whose size is set by $K$ and which can be submitted directly to existing Ising machines; this is the central purpose of the proposed reformulation. Since the framework places no particular requirement on the solver, progress in the size and precision of Ising hardware translates directly into a larger $K$ and fewer iterations.

\section{Complete reconstruction results (Sec.~5.2)}\label{sec:s7}

\begin{figure*}[p]
\centering
\includegraphics[width=\linewidth]{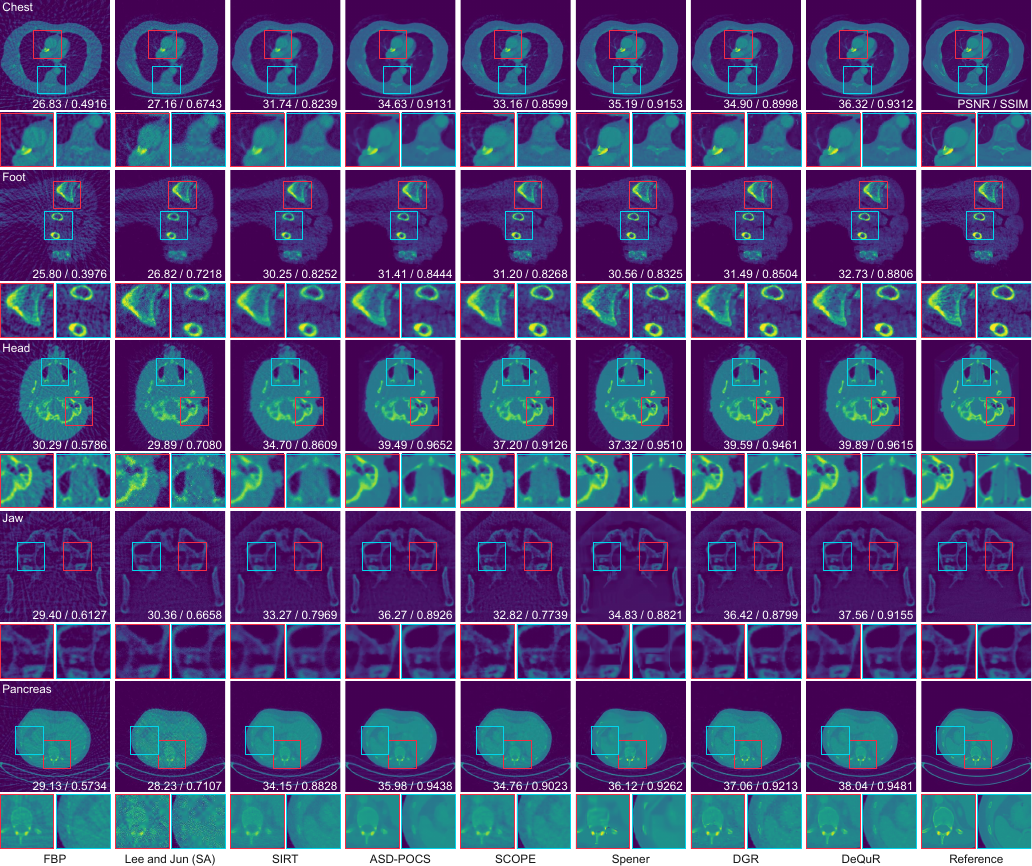}
\caption{Reconstructions of the medical simulated objects (chest, foot, head, jaw, and pancreas). Numbers give PSNR / SSIM, and magnifications of the boxed regions are shown below.}
\label{fig:s1}
\end{figure*}

\begin{figure*}[p]
\centering
\includegraphics[width=\linewidth]{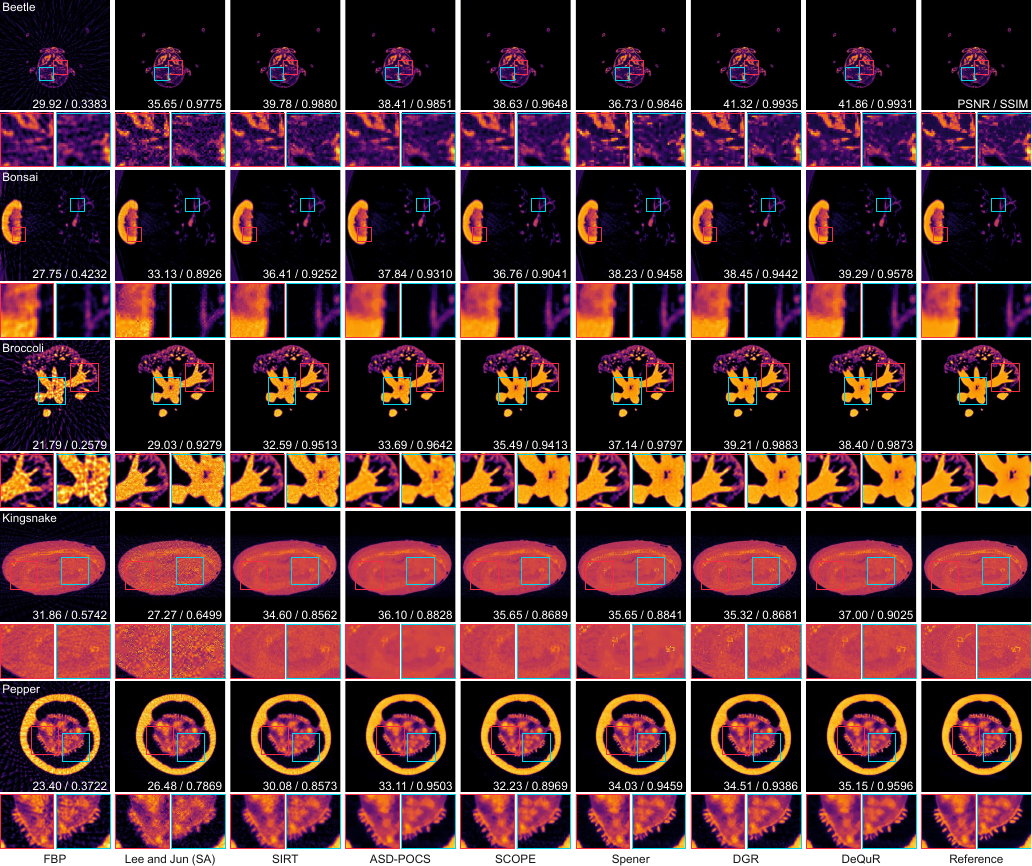}
\caption{Reconstructions of the biological simulated objects (beetle, bonsai, broccoli, kingsnake, and pepper).}
\label{fig:s2}
\end{figure*}

\begin{figure*}[p]
\centering
\includegraphics[width=\linewidth]{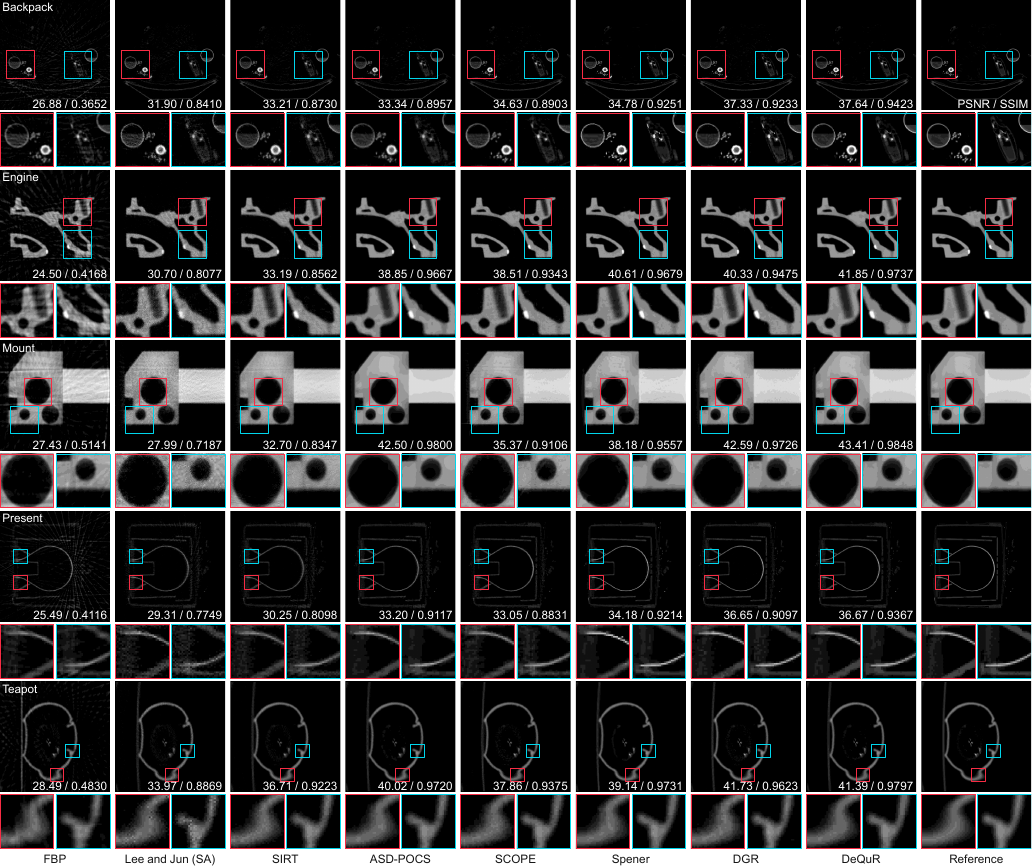}
\caption{Reconstructions of the industrial simulated objects (backpack, engine, mount, present, and teapot).}
\label{fig:s3}
\end{figure*}

\begin{figure*}[p]
\centering
\includegraphics[width=\linewidth]{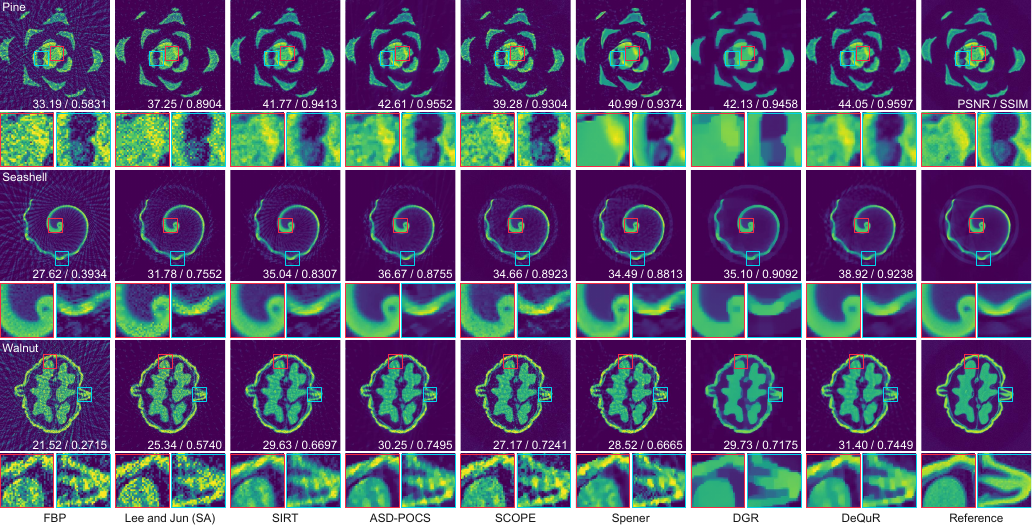}
\caption{Reconstructions of the measured pine, seashell, and walnut data. The references are 721-view FDK reconstructions.}
\label{fig:s4}
\end{figure*}

Figures~\ref{fig:s1}--\ref{fig:s4} extend Fig.~\ref{fig:3} of the main paper to all 15 simulated objects and the 3 measured datasets. For each object, a representative slice is shown (seed 2025), with magnifications of the two boxed regions below; the numbers give PSNR / SSIM on the full image. The reference images of the measured pine, seashell, and walnut data are 721-view FDK reconstructions, and the mean of layers 127 and 128 is taken as the 2D reference.

\end{document}